\documentclass{article}
\usepackage[
  letterpaper,
  top=1.3in,
  bottom=1.3in,
  left=1.3in,
  right=1.3in
]{geometry}

\usepackage[round]{natbib}
\usepackage{amsmath,amssymb,amsthm}
\usepackage{booktabs}
\usepackage{graphicx}
\usepackage{xcolor}
\usepackage{multirow}
\usepackage{authblk}
\usepackage{comment}
\usepackage[skip=4pt]{caption}
\usepackage{subfig}
\usepackage{float}
\usepackage{placeins}

\usepackage{algorithm}
\usepackage{algpseudocode}

\usepackage{tikz}
\usetikzlibrary{shapes,arrows}

\tikzstyle{decision} = [
  diamond,
  draw,
  text width=1em,
  text badly centered,
  node distance=3cm,
  inner sep=0pt
]
\tikzstyle{block} = [
  circle,
  draw,
  text width=1em,
  text centered,
  minimum height=2em
]

\usepackage[
  colorlinks=true,
  citecolor=blue,
  linkcolor=blue,
  urlcolor=blue
]{hyperref}
\usepackage[nameinlink]{cleveref}

\theoremstyle{plain}
\newtheorem{theorem}{Theorem}[section]

\theoremstyle{definition}
\newtheorem{definition}[theorem]{Definition}

\theoremstyle{remark}
\newtheorem{remark}[theorem]{Remark}

\crefname{theorem}{theorem}{theorems}
\Crefname{theorem}{Theorem}{Theorems}

\crefname{lemma}{lemma}{lemmas}
\Crefname{lemma}{Lemma}{Lemmas}

\crefname{proposition}{proposition}{propositions}
\Crefname{proposition}{Proposition}{Propositions}

\crefname{corollary}{corollary}{corollaries}
\Crefname{corollary}{Corollary}{Corollaries}

\crefname{definition}{definition}{definitions}
\Crefname{definition}{Definition}{Definitions}

\crefname{condition}{condition}{conditions}
\Crefname{condition}{Condition}{Conditions}

\crefname{remark}{remark}{remarks}
\Crefname{remark}{Remark}{Remarks}

\crefname{example}{example}{examples}
\Crefname{example}{Example}{Examples}

\crefname{case}{case}{cases}
\Crefname{case}{Case}{Cases}

\newcommand\BibTeX{{\rmfamily B\kern-.05em \textsc{i\kern-.025em b}\kern-.08em
T\kern-.1667em\lower.7ex\hbox{E}\kern-.125emX}}

\title{Screening-Guided Multiple Testing for Strong Familywise Error Control}

\author[1]{Li Yu}
\author[2]{Wenge Guo}

\affil[1]{Biostatistics at Syndax Pharmaceuticals, New York, NY, USA}
\affil[2]{Department of Mathematical Sciences, New Jersey Institute of Technology, Newark, NJ, USA}
\affil[ ]{\textit{Email:} wenge.guo@njit.edu}

\date{\today}

\begin{document}
\maketitle

\begin{abstract}
Two-stage procedures often screen hypotheses before formal testing.
We study how to give the selected hypotheses priority while retaining
opportunities to detect signals below the screening cutoff. We develop
three procedures for strong control of the familywise error rate (FWER).
Adaptive two-stage Bonferroni estimates the true-null count in the
selected family and uses it in the Bonferroni denominator. Selective
gatekeeping uses truncated Holm rejections in the selected family to
determine the level available for ordinary Holm in the nonselected
family. Data-driven weighted selective testing allocates level across
families using the screening statistics and applies adaptive Bonferroni
within each family receiving a positive share.

We extend the framework to ordered blocks formed by ranking the
hypotheses by their screening statistics. We establish finite-sample
strong FWER control conditional on the full screening vector and hence
unconditionally. Gatekeeping requires conditional super-uniformity of
the true-null testing $p$-values, and the adaptive and weighted
procedures additionally use conditional independence. Simulations
show when adaptation and weighting improve power, when recycling
recovers signals missed by screening, and how dependence affects FWER.
An exploratory HIV microarray analysis illustrates the resulting
level allocations and rejection sets.
\end{abstract}


\section{Introduction}
\label{sec:introduction}

Large-scale studies often provide auxiliary information that can
help prioritize hypotheses. In gene expression studies, for example,
overall variability can help identify features to examine before
testing for differences between groups. Independent filtering uses
such information to reduce the number of tests while preserving
the validity of the testing $p$-values under the null
\citep{bourgon2010independent}. A useful screen can concentrate signals
in the selected family, yet leave some detectable signals below the
screening cutoff. This raises a practical question. How can we give
the selected hypotheses priority while preserving opportunities to
detect signals in the nonselected family?

Many covariate-assisted methods target the false discovery rate
(FDR), the expected proportion of false rejections among all
rejections, with the proportion defined as zero when there are no
rejections \citep{ignatiadis2016data,korthauer2019practical}.
We focus on strong control of the familywise error rate (FWER),
which bounds the probability of at least one false rejection under
every configuration of true and false null hypotheses. When both
families are tested, this guarantee applies jointly to all their
rejections. Existing two-stage methods illustrate how screening can
improve power by reducing the multiplicity burden in the selected
family \citep{bourgon2010independent,dai2012two,guo2017analysis}.
Filtering has also been used to control the FWER in replicability
analysis based on partial conjunction hypotheses
\citep{wang2022detecting}. We use screening to form families of
prespecified hypotheses and examine how to adjust for multiplicity
within each family and allocate the overall significance level
across families.

We develop three procedures based on a common screening partition.
The \emph{adaptive two-stage Bonferroni procedure} tests the selected
family using an upper-tail estimate of its true-null count.
This adapts the Bonferroni denominator to the signal concentration
in the selected family and builds on work on adaptive multiplicity
adjustment
\citep{storey2004strong,finner2009controlling,guo2009note,sarkar2012adaptive}.
The other two procedures provide different routes to testing the
nonselected family. The \emph{selective two-stage gatekeeping
procedure} applies truncated Holm to the selected family and uses
its rejections to determine the level available for ordinary Holm
in the nonselected family, following the principle of significance
level recycling in gatekeeping and graphical multiple testing
\citep{dmitrienko2008general,bretz2009graphical}.
The \emph{data-driven weighted selective procedure} uses the
screening statistics to allocate the overall level before testing.
It then applies adaptive Bonferroni within each family that receives
a positive share. This construction builds on the use of auxiliary
information to assign testing weights
\citep{roeder2009genome,ignatiadis2016data,ignatiadis2021covariate}.
The nonselected family can therefore be tested whenever it receives
a positive share, even if the selected family yields no rejections.

Our error-control arguments condition on the full vector of
screening statistics, which determines the family partition and
any screening-based allocation. This formulation connects the
independent-filtering and post-selection perspectives
\citep{bourgon2010independent,fithian2014optimal,kuchibhotla2022post,neufeld2026inference,benjamini2014selective,goeman2024selection}.
It accommodates independent filtering under suitable independence
conditions as well as testing $p$-values calibrated from a conditional
null distribution. When features are dependent, validity given a
hypothesis's own screening statistic does not by itself establish
validity given the full screening vector. Conditional super-uniformity
of the true-null testing $p$-values given that vector suffices for
the gatekeeping procedures. The guarantees for the adaptive and
weighted procedures additionally use conditional independence of the
testing $p$-values. Under their respective assumptions, the procedures
provide finite-sample strong FWER control conditional on the screening
vector and hence unconditionally.

We extend the framework to ordered blocks formed by ranking the
hypotheses according to their screening statistics. The blockwise
procedures allow the adaptive denominator and the level allocation
to vary across the ranking, where the concentration of signals may
differ. We also develop a multistage gatekeeping extension.
The simulations examine when adaptation, recycling, and weighting
improve power and how dependence and reuse of the testing sample
for screening affect empirical FWER. An exploratory analysis of
HIV microarray data illustrates how the procedures allocate the
significance level and which hypotheses they reject.

Section~2 introduces the testing framework and conditional
assumptions. Sections~3 and~4 develop the two-family and blockwise
procedures, respectively. Section~5 reports the simulation studies,
Section~6 presents the HIV microarray application, and Section~7
discusses the findings and limitations. The appendix contains the
proofs, the multistage gatekeeping extension, and additional
simulation results.
\section{Problem Formulation}

Let $H_1,\ldots,H_m$ be null hypotheses indexed by
$I=\{1,\ldots,m\}$. Let $\mathcal P$ be the class of joint
distributions under consideration, with each $H_i$ a subset
of $\mathcal P$. For $\mathbb P\in\mathcal P$, write
\[
I_0(\mathbb P)=\{i\in I:\mathbb P\in H_i\}
\]
for the set of true-null indices. If $R\subseteq I$ denotes the
indices of the rejected hypotheses, strong control of the
familywise error rate (FWER) at level $\alpha$ requires
\[
\Pr_{\mathbb P}\{R\cap I_0(\mathbb P)\ne\varnothing\}
\leq \alpha
\qquad \text{for every } \mathbb P\in\mathcal P.
\]

\paragraph{Screening and testing statistics.}
For each $i\in I$, let $U_i$ be a screening statistic and $T_i$
a test statistic. Larger values of $U_i$ give $H_i$ higher
screening priority. The screening statistic may be informative
about the presence or magnitude of a signal or about the power
of the test. Let $P_i$ denote the testing $p$-value. It may be
computed from the marginal null distribution of $T_i$, in which
case $P_i=p_i(T_i)$, or from the null distribution of $T_i$
conditional on $U_i$, in which case $P_i=p_i(T_i,U_i)$.

\paragraph{Conditional assumptions.}
Let $\mathbf U=(U_1,\ldots,U_m)$. The error-control arguments
use the following conditions, as specified in the individual
results.
\begin{enumerate}
\item[(C1)] \emph{Conditional super-uniformity.}
For every $\mathbb P\in\mathcal P$ and $i\in I_0(\mathbb P)$,
\[
\Pr_{\mathbb P}(P_i\leq x\mid\mathbf U)\leq x
\qquad \text{almost surely for all } x\in[0,1].
\]

\item[(C2)] \emph{Conditional independence.}
For every $\mathbb P\in\mathcal P$, the testing $p$-values
$P_1,\ldots,P_m$ are mutually independent conditional on
$\mathbf U$.
\end{enumerate}
Condition \textnormal{(C1)} suffices for screened Bonferroni,
screened Holm, and the gatekeeping procedures developed below.
The adaptive Bonferroni and weighted procedures use both
\textnormal{(C1)} and \textnormal{(C2)}.

\paragraph{Independent filtering as a sufficient setting.}
When $P_i=p_i(T_i)$, the following assumptions imply
\textnormal{(C1)} and \textnormal{(C2)}.
\begin{enumerate}
\item[(A1)] Under every $\mathbb P\in\mathcal P$, the pairs
$(U_i,T_i)$, $i\in I$, are mutually independent.

\item[(A2)] For each $i\in I$ and every $\mathbb P\in H_i$,
$U_i$ and $T_i$ are independent.

\item[(A3)] For each $i\in I$ and every $\mathbb P\in H_i$,
the testing $p$-value is marginally valid:
\[
\Pr_{\mathbb P}(P_i\leq x)\leq x
\qquad \text{for all } x\in[0,1].
\]
\end{enumerate}
By \textnormal{(A1)}, the conditional joint law of the testing
$p$-values given $\mathbf U$ factors into their individual laws
given $U_i$, which establishes \textnormal{(C2)}. For a true
null, \textnormal{(A2)} and \textnormal{(A3)} give
\[
\Pr_{\mathbb P}(P_i\leq x\mid\mathbf U)
=
\Pr_{\mathbb P}(P_i\leq x\mid U_i)
=
\Pr_{\mathbb P}(P_i\leq x)
\leq x,
\]
which establishes \textnormal{(C1)}. This is the independent
filtering principle of \citet{bourgon2010independent}. The same
factorization under \textnormal{(A1)} holds for $P_i=p_i(T_i,U_i)$.
In that case, validity of each true-null $p$-value conditional
on its own $U_i$ gives \textnormal{(C1)} directly.

\paragraph{Screening and testing.}
For a prespecified threshold $\tau$, define the selected set
and its size by
\[
S=\{i\in I:U_i>\tau\},\qquad M=|S|.
\]
A procedure restricted to $S$ makes no rejections if $S$ is
empty. Procedures that also test $I\setminus S$ specify their
own rules for empty families. When testing uses ordered
$p$-values within $S$, write $P_{(1)}\leq\cdots\leq P_{(M)}$
and let $H_{(1)},\ldots,H_{(M)}$ be the corresponding hypotheses,
with ties broken by index.

Conditional on $\mathbf U$, the set $S$ is fixed. For example,
screened Bonferroni rejects $H_i$ for $i\in S$ whenever
$P_i\leq\alpha/M$. On $\{M>0\}$, the union bound and
\textnormal{(C1)} give
\[
\begin{aligned}
\Pr_{\mathbb P}\{R\cap I_0(\mathbb P)\ne\varnothing
                 \mid\mathbf U\}
&\leq
\sum_{i\in S\cap I_0(\mathbb P)}
\Pr_{\mathbb P}(P_i\leq\alpha/M\mid\mathbf U)\\
&\leq \alpha\frac{|S\cap I_0(\mathbb P)|}{M}
\leq \alpha.
\end{aligned}
\]
Screened Holm also controls the conditional FWER under
\textnormal{(C1)}. Averaging over $\mathbf U$ gives
unconditional strong FWER control for either procedure.

\paragraph{Example 1. Overall variance and the two-sample $t$-test.}
For each variable $X_i$, suppose we observe two independent normal
samples of sizes $n_{i1}$ and $n_{i2}$, with means $\mu_{i1}$ and
$\mu_{i2}$ and a common variance $\sigma_i^2$. To test
$H_i:\mu_{i1}=\mu_{i2}$, we use the overall sample variance $U_i$
as a screening statistic. We compute $U_i$ by combining the two
samples and measuring variability around the grand mean, ignoring
group labels. Writing $n_i=n_{i1}+n_{i2}$, we have
\[
\mathbb{E}[U_i]
=
\sigma_i^2
+
\frac{n_{i1}n_{i2}}{n_i(n_i-1)}
(\mu_{i1}-\mu_{i2})^2.
\]
Thus, for fixed sample sizes and within-group variance, the expected
overall variance increases with the absolute difference between the
group means. Screening for large values of $U_i$ can therefore help
prioritize hypotheses with a signal.

Under $H_i$, $U_i$ is independent of the usual pooled two-sample
$t$-statistic $T_i$ \citep{bourgon2010independent}. Consequently,
the corresponding $p$-value is uniformly distributed on $[0,1]$
conditional on $U_i$ under the null. If the data are also independent
across hypotheses, then \textnormal{(A1)}--\textnormal{(A3)} hold
and imply \textnormal{(C1)} and \textnormal{(C2)}.

\paragraph{Example 2. Total count and an exact test of two Poisson rates.}
For each $i$, let $X_i$ and $Y_i$ be independent Poisson counts
with means $a_i\lambda_{i1}$ and $b_i\lambda_{i2}$, respectively,
where $a_i,b_i>0$ are known exposures. To test
$H_i:\lambda_{i1}=\lambda_{i2}$, we screen using the total count
$U_i=X_i+Y_i$. The test uses the number of events in the first
group, $T_i=X_i$, and calibrates it at the observed total.
Under $H_i$, for each $u$ with positive probability,
\[
X_i\mid U_i=u
\sim \operatorname{Binomial}\!\left(u,\frac{a_i}{a_i+b_i}\right).
\]
The resulting exact binomial $p$-value is super-uniform
conditional on $U_i$. If the count pairs are independent across
hypotheses, conditioning on the full screening vector leaves
these individual conditional laws unchanged and the testing
$p$-values conditionally independent. Thus
\textnormal{(C1)} and \textnormal{(C2)} hold by conditional
calibration and independence across hypotheses.
\section{Proposed Two-Stage Multiple Testing Procedures}

We develop three screening-guided procedures for strong 
familywise error rate control. All three
begin with the same screening rule. For a prespecified
threshold $\tau$, define
\[
S=\{i\in I:U_i>\tau\},\qquad G_1=S,\qquad G_2=I\setminus S.
\]
Let $F_g=\{H_i:i\in G_g\}$ be the corresponding family,
$m_g=|G_g|$ its size, and $m_{0g}=|G_g\cap I_0|$ its
true-null count, where $I_0$ is the set of true-null indices.

Adaptive two-stage Bonferroni tests only $F_1$ at level $\alpha$,
using an estimate of its true-null count $m_{01}$ as the
Bonferroni denominator. Selective gatekeeping applies truncated
Holm to $F_1$ at level $\alpha$ and uses the primary rejections
to determine the level transferred to $F_2$, where ordinary
Holm is applied. Data-driven weighted selective testing uses
the screening statistics to allocate $\alpha$ across the two
families before testing and applies adaptive Bonferroni within
each family that receives a positive share.

Under the conditions given below, all three procedures control
the FWER conditional on $\mathbf U=(U_1,\ldots,U_m)$.
Conditioning on $\mathbf U$ fixes the family partition and the
shares in the weighted procedure. The gatekeeping transfer
also depends on the primary testing outcomes and is accounted
for separately in its proof.

\subsection{Adaptive Two-Stage Bonferroni Procedure}

Ordinary two-stage Bonferroni tests each selected hypothesis
at level $\alpha/|S|$. When screening enriches $S$ with false
null hypotheses, the number of true nulls in $S$ can be
substantially smaller than $|S|$. We therefore use a Storey-type
estimate of the true-null count in the Bonferroni denominator
\citep{storey2004strong,benjamini2006adaptive}.

For any family of indices $G\subseteq I$ and fixed
$\lambda\in(0,1)$, let
\[
Q_G(\lambda)=\sum_{i\in G}\mathbf{1}\{P_i>\lambda\},
\qquad
\widehat m_0(G)=\frac{Q_G(\lambda)+1}{1-\lambda}.
\]
For $S\ne\varnothing$, the corresponding estimate of the
true-null proportion is
\begin{equation}\label{pi}
\widehat\pi_S=\frac{\widehat m_0(S)}{|S|}
=\frac{Q_S(\lambda)+1}{(1-\lambda)|S|}.
\end{equation}
The $+1$ correction keeps the denominator positive and
enters the leave-one-out bound below.

\begin{definition}[Adaptive two-stage Bonferroni procedure]
If $S=\varnothing$, make no rejections. Otherwise, reject each
$H_i$ with $i\in S$ for which
\[
P_i\leq \frac{\alpha}{\widehat m_0(S)}
=\frac{\alpha(1-\lambda)}{Q_S(\lambda)+1}.
\]
\end{definition}

The upper-tail count $Q_S(\lambda)$ measures how many selected
$p$-values are large enough to contribute to the estimated
true-null count. When many selected $p$-values are small, the
adaptive denominator can fall below $|S|$ and increase the
cutoff for all hypotheses in $S$. Weak signals and conservative
null $p$-values can increase the upper-tail count and reduce
this advantage.

\begin{remark}[Choice of $\lambda$]
The adaptive cutoff exceeds $\alpha/|S|$ exactly when
$Q_S(\lambda)+1<(1-\lambda)|S|$. Thus a larger cutoff is
possible only if $(1-\lambda)|S|>1$. For example, with
$\lambda=0.9$, screening must retain at least 11 hypotheses
for the adaptive cutoff to exceed the ordinary cutoff.
If screening is expected to leave a small family, this
condition gives a reason to prespecify a moderate value of
$\lambda$. The FWER guarantee holds for every fixed
$\lambda\in(0,1)$.
\end{remark}

The following theorem bounds the conditional FWER within a single
family. The bound applies to any family and testing level determined
by the screening statistics $\mathbf U$.

\begin{theorem}\label{thm:adaptive-selective-bonferroni}
Suppose that \textnormal{(C1)} and \textnormal{(C2)} hold, and fix
$\lambda\in(0,1)$. Let $G\subseteq I$ be a $\mathbf U$-measurable
family, and let $\beta\in[0,\alpha]$ be a $\mathbf U$-measurable
testing level. If $\beta>0$, reject each $H_i$ with $i\in G$ and
$P_i\leq\beta/\widehat m_0(G)$. If $\beta=0$, make no rejections.
Then, almost surely,
\[
\Pr\{\text{at least one false rejection in }G\mid\mathbf U\}
\leq \beta\bigl(1-\lambda^{|G\cap I_0|}\bigr)
\leq \beta.
\]
\end{theorem}

Taking $G=S$, the selected family, and $\beta=\alpha$ establishes
strong FWER control for the adaptive two-stage Bonferroni procedure
conditional on $\mathbf U$. Averaging over $\mathbf U$ gives
unconditional control at the same level. For the weighted procedure,
we apply the bound to each family at its allocated testing level.

For each true null in $G$, the proof bounds its rejection probability
using a cutoff based on a leave-one-out upper-tail count. Conditional
on $\mathbf U$, this cutoff is independent of the $p$-value being
tested. A binomial comparison then bounds the sum of the conditional
rejection probabilities over the true nulls in $G$. The full proof
is given in Appendix~\ref{app:proof-adaptive-selective-bonferroni}.

\subsection{Selective Two-Stage Gatekeeping Procedure}

Selective gatekeeping treats the screened family $F_1$ as the
primary family and the remaining family $F_2$ as the secondary
family. We apply truncated Holm in $F_1$ and transfer a portion
of the significance level to $F_2$ based on the primary
rejections. The truncation parameter controls the trade-off
between increasing the primary testing cutoffs and preserving
level for secondary testing. The construction applies the
general multistage gatekeeping framework of \citet{dmitrienko2008general}
to a family partition determined by screening.

\begin{definition}[Selective two-stage gatekeeping procedure]
Fix a truncation parameter $\gamma\in[0,1)$.
\begin{enumerate}
\item If $F_1=\varnothing$, apply ordinary Holm to $F_2$ at
level $\alpha$ and stop.

\item Otherwise, let $m_1=|F_1|$ and order the primary
$p$-values as $P_{1(1)}\leq\cdots\leq P_{1(m_1)}$.
Apply the truncated Holm step-down procedure with critical
values
\[
c_j(\gamma)=
\alpha\left\{\frac{\gamma}{m_1-j+1}
             +\frac{1-\gamma}{m_1}\right\},
\qquad j=1,\ldots,m_1.
\]
Reject the hypotheses in order until the first
$P_{1(j)}>c_j(\gamma)$, at which point testing in $F_1$
stops. Let $\mathcal R_1$ be the primary rejection set and
write $r_1=|\mathcal R_1|$.

\item Apply ordinary Holm to $F_2$ at level
\[
\alpha_2=
\begin{cases}
\displaystyle \alpha(1-\gamma)\frac{r_1}{m_1},
    & 0\leq r_1<m_1,\\[6pt]
\alpha, & r_1=m_1.
\end{cases}
\]
Make no secondary rejections if $\alpha_2=0$ or
$F_2=\varnothing$. The final rejection set is the union of
the primary and secondary rejection sets.
\end{enumerate}
\end{definition}

At $\gamma=0$, the primary cutoffs are all equal to
$\alpha/m_1$, and the procedure reduces to Bonferroni in
$F_1$ followed by Holm in $F_2$ at level $\alpha r_1/m_1$.
For $\gamma>0$, the first primary cutoff remains
$\alpha/m_1$ and subsequent cutoffs are larger. If the same
proper subset of $F_1$ is rejected, the transferred level
is reduced by a factor of $1-\gamma$. A larger $\gamma$
can nevertheless increase the transfer if it generates
sufficiently many additional primary rejections. Rejection
of the entire primary family releases the full level
$\alpha$ for secondary testing.

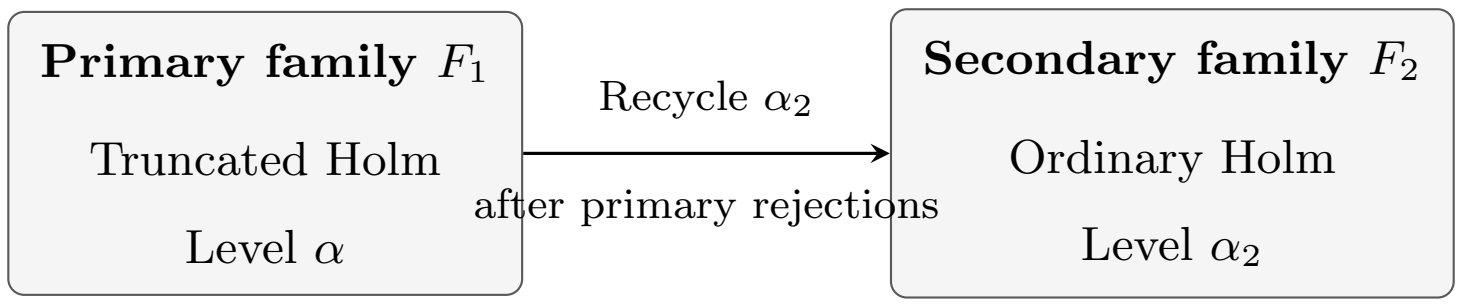
\begin{figure}[t]
\centering
\begin{tikzpicture}[
  >=stealth,
  family/.style={
    draw=black!65,
    fill=black!4,
    rounded corners=3pt,
    minimum width=3.0cm,
    minimum height=1.55cm,
    align=center,
    font=\small,
    inner sep=6pt
  }
]
\node[family] (primary) at (0,0)
  {\textbf{Primary family \(F_1\)}\\[2pt]
   Truncated Holm\\
   Level \(\alpha\)};

\node[family] (secondary) at (6,0)
  {\textbf{Secondary family \(F_2\)}\\[2pt]
   Ordinary Holm\\
   Level \(\alpha_2\)};

\draw[->, semithick] (primary.east) --
  node[midway, above=3pt, font=\footnotesize] {Recycle \(\alpha_2\)}
  node[midway, below=3pt, font=\footnotesize] {after primary rejections}
  (secondary.west);
\end{tikzpicture}
\caption{Selective two-stage gatekeeping when both families are
nonempty. The number of primary rejections and the truncation
parameter determine the level \(\alpha_2\) available for secondary
testing.}
\label{selective-gatekeeping}
\end{figure}

\begin{theorem}\label{thm:selective-gatekeeping}
Suppose that \textnormal{(C1)} holds. Then the selective
two-stage gatekeeping procedure strongly controls the FWER
at level $\alpha$, both conditional on $\mathbf U$ and
unconditionally.
\end{theorem}

Before the first false rejection in $F_1$, the unrejected
primary set contains all true primary nulls. Its error-rate
bound therefore limits how much level can reach $F_2$.
Adding the primary error bound and the bound for the first
false rejection in $F_2$ gives $\alpha$.
The full proof is given in Appendix~\ref{app:proof-selective-gatekeeping}.

The proof permits dependence among the testing \(p\)-values
once conditional super-uniformity has been established.
Larger values of $\gamma$ give greater priority to primary
discoveries. Their effect on total power depends on whether
the additional primary rejections compensate for changes in
the level available to detect signals in $F_2$.

\subsection{Data-Driven Weighted Selective Procedure}

The screening statistics determine both the family partition
and each family's share $a_g$ of the overall significance level
$\alpha$. Within each family $F_g$ with $a_g>0$, we apply
adaptive Bonferroni at level $\alpha a_g$, using the testing
$p$-values in $F_g$ to estimate its true-null count. Because the
shares depend only on the screening statistics, the nonselected
family $F_2$ can be tested whenever $a_2>0$, even if testing
$F_1$ yields no rejections.

The use of auxiliary information to set testing priorities
is related to independent hypothesis weighting
\citep{ignatiadis2016data}. The cross-weighting framework of
\citet{ignatiadis2021covariate} also accommodates FWER control.
Our construction combines screening-based allocation across
families with adaptive multiplicity adjustment within each family.

\paragraph{Oracle motivation.}
For each nonempty family, let $\pi_{0g}=m_{0g}/m_g$ and
$\pi_{1g}=1-\pi_{0g}$. If the false-null proportions were
known and their sum were positive, the share
\[
a_g^\circ=\frac{\pi_{1g}}{\sum_{h:m_h>0}\pi_{1h}}
\]
would prioritize families with a higher concentration of
signals. Two families with equal signal proportions would
receive equal shares, even if their sizes differ. Their
per-hypothesis cutoffs could still differ because of the
within-family multiplicity adjustment. If $m_{0g}>0$,
testing each hypothesis in $F_g$ at level
$\alpha a_g^\circ/m_{0g}$ would bound the conditional FWER
in $F_g$ by $\alpha a_g^\circ$. A family with $m_{0g}=0$
cannot contribute a false rejection.

\paragraph{Estimating the family shares.}
For the proposed allocation, assume the screening statistics
admit continuous null calibration. Let $\widetilde P_i$ be
the upper-tail $p$-value computed from $U_i$. Assume that the
screening threshold corresponds to a common null selection
probability $\lambda_0\in(0,1)$ and that the screening rule
can be written as $S=\{i:\widetilde P_i<\lambda_0\}$, up to
boundary events of probability zero. Under a true null,
$\widetilde P_i$ is uniform on $(0,1)$. Conditional on family
membership, its distribution is uniform on $(0,\lambda_0)$
in $F_1$ and on $(\lambda_0,1)$ in $F_2$.

Choose $0<\lambda_1<\lambda_0<\lambda_2<1$. The conditional
probabilities that a true-null screening $p$-value exceeds
its within-family cutoff are
\[
c_1=\frac{\lambda_0-\lambda_1}{\lambda_0},
\qquad
c_2=\frac{1-\lambda_2}{1-\lambda_0}.
\]
For example, in $F_1$ the interval above $\lambda_1$ occupies
a fraction $(\lambda_0-\lambda_1)/\lambda_0$ of the truncated
null support. Dividing the observed upper-tail count by $c_g$
estimates the number of true nulls that could account for that
count. False nulls can also contribute to the upper tail. Attributing
those contributions to true nulls can lead to an underestimate
of the signal proportion.

For a nonempty family, define the estimated signal proportion
by
\[
\widetilde\pi_{1g}
=\left[
1-\frac{\sum_{i\in G_g}\mathbf{1}\{\widetilde P_i>\lambda_g\}}
        {c_gm_g}
\right]_+,
\qquad [x]_+=\max(x,0).
\]
The midpoint choices $\lambda_1=\lambda_0/2$ and
$\lambda_2=(1+\lambda_0)/2$ give $c_1=c_2=1/2$.

Set $a_g=0$ for an empty family. For each nonempty family,
set
\[
a_g=
\begin{cases}
\displaystyle
\frac{\widetilde\pi_{1g}}
     {\sum_{h:m_h>0}\widetilde\pi_{1h}},
& \displaystyle\sum_{h:m_h>0}\widetilde\pi_{1h}>0,\\[8pt]
m_g/m,
& \displaystyle\sum_{h:m_h>0}\widetilde\pi_{1h}=0.
\end{cases}
\]
Thus the shares are nonnegative, sum to one, and are fixed
conditional on $\mathbf U$. If both nonempty families have
zero estimated signal proportions, the level is split in
proportion to family size. If only one family is nonempty,
it receives the entire level.

\begin{definition}[Data-driven weighted selective procedure]
Compute the shares $a_1$ and $a_2$ from the screening
statistics. In each family with $a_g>0$, reject each $H_i$,
$i\in G_g$, for which
\[
P_i\leq\frac{\alpha a_g}{\widehat m_0(G_g)}
=\frac{\alpha a_g(1-\lambda)}{Q_{G_g}(\lambda)+1}.
\]
Make no rejections in a family with $a_g=0$.
\end{definition}

For a nonempty selected family, the choice $(a_1,a_2)=(1,0)$
in this formulation recovers adaptive two-stage Bonferroni.
The proposed screening-based allocation can also assign
a positive share to the nonselected family. Thus the same
within-family testing rule applies whether inference is
restricted to the selected family or extended to both
families.

\begin{theorem}\label{thm:weighted-selective}
Suppose that \textnormal{(C1)} and \textnormal{(C2)} hold.
Then the data-driven weighted selective procedure strongly controls
the FWER at level $\alpha$ conditional on $\mathbf U$ (almost surely)
and hence also unconditionally. The same guarantee holds for any
nonnegative, $\mathbf U$-measurable allocation shares that assign zero
to empty families and sum to one whenever at least one family is nonempty.
\end{theorem}

Conditional on $\mathbf U$, the family shares are fixed.
Theorem~\ref{thm:adaptive-selective-bonferroni} bounds the conditional
FWER within each family by its allocated significance level.
A union bound then gives an overall conditional FWER of at most
$\alpha$, and averaging over $\mathbf U$ yields unconditional control.
The full proof is given in Appendix~\ref{app:proof-weighted-selective}.

\begin{remark}
The proposed allocation uses continuous screening calibration and
a common null selection probability to estimate the signal proportion
in each family. These estimates determine how the testing level is
distributed across families. The FWER guarantee follows from the
conditional adaptive Bonferroni bound and applies to every allocation
satisfying the conditions of Theorem~\ref{thm:weighted-selective}.
For example, if both families are nonempty and exactly one has an
estimated signal proportion of zero, the proposed allocation assigns
the full testing level to the other family.
\end{remark}

\paragraph{Choosing among the three procedures.}
Adaptive two-stage Bonferroni is suited to analyses in which
formal testing is restricted to the screened family. Its
potential gain comes from adjusting for fewer than $|S|$
effective tests. Selective gatekeeping is suited to analyses
that give the screened family priority and allow secondary
testing when primary evidence supports a transfer. Weighted
selective testing is suited to analyses in which either family
may warrant testing based on the screening information. Its
performance depends on how well the screening-based scores
guide the allocation and how well the testing $p$-values
estimate the effective multiplicity in each family. These
differences motivate examining discoveries in each family
separately, in addition to the total number of discoveries.
\section{Blockwise Extensions of Selective Procedures}

The procedures in the preceding section use screening to
distinguish selected from nonselected hypotheses. We now use
the screening statistics to form an ordered partition of the
full family. This allows the testing level and the multiplicity
adjustment to vary across groups of hypotheses with different
levels of screening evidence.

Let $\sigma$ order the indices by decreasing screening statistic,
so that
\[
U_{\sigma(1)}\geq \cdots \geq U_{\sigma(m)},
\]
with ties broken by index. For a prespecified number of blocks
$K\in\{1,\ldots,m\}$ and cut points
$0=b_0<b_1<\cdots<b_K=m$, define
\[
B_\ell=\{\sigma(j):b_{\ell-1}<j\leq b_\ell\},
\qquad \ell=1,\ldots,K.
\]
The first block contains the hypotheses with the largest
screening statistics, and the last contains those with the
smallest. When the screening statistic is informative about
signal abundance, a finer partition can distinguish groups
that would otherwise be pooled. Increasing $K$ also leaves
fewer observations per block for estimating the true-null count
when the blocks are of comparable size. Conditioning on
$\mathbf U$ fixes the partition for the error-control arguments.

Appendix~\ref{app:blockwise-gatekeeping} extends selective
gatekeeping to ordered blocks, allowing each block to receive
an initial share of the significance level as well as level
recycled from the preceding block.

\subsection{Blockwise Adaptive Bonferroni Procedure}

We allocate level $\alpha/K$ to each of the $K$ blocks and
apply adaptive Bonferroni separately within each block. The
rejection cutoffs can differ across blocks because the
true-null count is estimated separately in each block.

\begin{definition}[Blockwise adaptive Bonferroni procedure]
Fix $\lambda\in(0,1)$. For each block $B_\ell$, compute
\[
Q_{B_\ell}(\lambda)
=\sum_{i\in B_\ell}\mathbf{1}\{P_i>\lambda\},
\qquad
\widehat m_0(B_\ell)
=\frac{Q_{B_\ell}(\lambda)+1}{1-\lambda}.
\]
Reject each $H_i$ with $i\in B_\ell$ for which
\[
P_i\leq
\frac{\alpha/K}{\widehat m_0(B_\ell)}
=\frac{\alpha(1-\lambda)}
       {K\{Q_{B_\ell}(\lambda)+1\}}.
\]
The final rejection set is the union of the rejections across
the $K$ blocks.
\end{definition}

\begin{theorem}\label{thm:blockwise-adaptive}
Suppose that the true-null testing $p$-values are super-uniform
conditional on $\mathbf U$ and that the testing $p$-values
are mutually independent conditional on $\mathbf U$
\textnormal{(C1)--(C2)}. Then the blockwise adaptive Bonferroni
procedure strongly controls the FWER at level $\alpha$, both
conditional on $\mathbf U$ and unconditionally.
\end{theorem}

Conditional on $\mathbf U$, the partition is fixed. The
single-family adaptive Bonferroni bound applies to each block
at level $\alpha/K$, and the union bound gives the overall
guarantee. The proof is given in
Appendix~\ref{app:proof-blockwise-adaptive}.

\paragraph{Effect of block size.}
The adaptive cutoff in $B_\ell$ exceeds the ordinary Bonferroni
cutoff $\alpha/(K|B_\ell|)$ precisely when
\[
Q_{B_\ell}(\lambda)+1 < (1-\lambda)|B_\ell|.
\]
A larger cutoff is therefore possible only if
$(1-\lambda)|B_\ell|>1$. Small blocks can limit the gain from
adaptation. Equal allocation also provides a benchmark for
assessing screening-based weighting on the same partition.

\subsection{Blockwise Data-Driven Weighted Selective Procedure}

We extend the two-family weighted procedure by using the
screening statistics to assign each block $B_\ell$ a share
$a_\ell$ of the overall significance level $\alpha$. Within
each block with a positive share, the testing $p$-values
determine the adaptive Bonferroni denominator
$\widehat m_0(B_\ell)$.

\paragraph{Screening-based allocation.}
An oracle version of the allocation rule assigns shares
proportional to the true false-null proportions in the
blocks whenever at least one block contains a false null.
To construct data-driven shares, let $\widetilde P_i$
be an upper-tail screening score on the $p$-value scale,
with $\widetilde P_{[j]}=\widetilde P_{\sigma(j)}$
nondecreasing along the screening ranking. Let
$0=b_0<b_1<\cdots<b_K=m$ denote the block endpoints in
that ranking, so that
\[
B_\ell=\{\sigma(j): b_{\ell-1}<j\leq b_\ell\},
\qquad \ell=1,\ldots,K.
\]
Thus $b_\ell$ is the last rank in block $B_\ell$.

Set $d_0=0$ and $d_K=1$. For each $\ell=1,\ldots,K-1$,
place a cutoff on the screening-score scale halfway
between the last score in block $B_\ell$ and the first
score in block $B_{\ell+1}$,
\[
d_\ell=
\frac{\widetilde P_{[b_\ell]}+\widetilde P_{[b_\ell+1]}}{2}.
\]
For each block $B_\ell$, let $v_\ell$ be the midpoint
of its score interval,
\[
v_\ell=\frac{d_{\ell-1}+d_\ell}{2},
\qquad \ell=1,\ldots,K.
\]
The allocation score is
\[
s_\ell=
\left[
1-\frac{2}{|B_\ell|}
 \sum_{i\in B_\ell}\mathbf{1}\{\widetilde P_i>v_\ell\}
\right]_+,
\qquad [x]_+=\max\{x,0\}.
\]

The factor of two is motivated by the fixed-interval
construction for two families. A uniform null screening
score, conditional on falling in a fixed interval, has
probability $1/2$ of exceeding the interval midpoint.
If few false-null scores fall in the upper half, twice
the upper-half count approximates the number of true nulls
in the interval. Subtracting this count divided by the block
size from one, and truncating at zero, gives the score above.
For the rank-based blocks considered here, the interval
boundaries depend on the observed screening scores. We
therefore use $s_\ell$ to allocate the testing level.

Set
\[
a_\ell=
\begin{cases}
\displaystyle \frac{s_\ell}{\sum_{h=1}^K s_h},
    & \text{if } \sum_{h=1}^K s_h>0,\\[8pt]
\displaystyle \frac{|B_\ell|}{m},
    & \text{if } \sum_{h=1}^K s_h=0.
\end{cases}
\]
The shares are nonnegative and sum to one. If at least one
score is positive, blocks with zero scores receive zero
testing level. If all scores are zero, the testing level
is allocated in proportion to block size.

\begin{definition}[Blockwise data-driven weighted selective procedure]
Fix $\lambda\in(0,1)$ and use $Q_{B_\ell}(\lambda)$ and
$\widehat m_0(B_\ell)$ as defined above. In each block
with $a_\ell>0$, reject every $H_i$ with $i\in B_\ell$
for which
\[
P_i\leq
\frac{\alpha a_\ell}{\widehat m_0(B_\ell)}
=\frac{\alpha a_\ell(1-\lambda)}
       {Q_{B_\ell}(\lambda)+1}.
\]
Make no rejections in blocks with $a_\ell=0$. The final
rejection set is the union of the blockwise rejection sets.
\end{definition}

\begin{theorem}\label{thm:blockwise-weighted}
Suppose that the true-null testing $p$-values are super-uniform
conditional on $\mathbf U$ and that the testing $p$-values
are mutually independent conditional on $\mathbf U$
\textnormal{(C1)--(C2)}.
Then the blockwise data-driven weighted selective procedure
strongly controls the FWER at level $\alpha$ conditional on
$\mathbf U$ (almost surely) and hence also unconditionally.
The same guarantee holds for any $\mathbf U$-measurable
partition into nonempty blocks and any nonnegative,
$\mathbf U$-measurable block shares that sum to one.
\end{theorem}

Conditional on $\mathbf U$, both the partition and the
allocation shares are fixed. The single-family adaptive
Bonferroni bound gives a conditional FWER of at most
$\alpha a_\ell$ in block $B_\ell$. The union bound gives
an overall conditional FWER of at most
$\sum_{\ell=1}^K \alpha a_\ell=\alpha$, and averaging over
$\mathbf U$ gives unconditional control. The proof is given
in Appendix~\ref{app:proof-blockwise-weighted}.

Setting $a_\ell=1/K$ recovers equal-allocation blockwise
adaptive Bonferroni. Comparing the two rules on the same
partition isolates the effect of reallocating the significance
level. Both procedures control the FWER under
\textnormal{(A1)--(A3)} in the independent-filtering setting.
They also control the FWER whenever the conditional assumptions
\textnormal{(C1)--(C2)} hold directly, as in the conditionally
calibrated Poisson example with independent count pairs across
hypotheses.
\section{Simulation Studies}
\label{sec:simulations}

We assess empirical FWER and power at overall level
$\alpha=0.05$. The main experiments compare two-family and
blockwise procedures under independent testing and screening.
We then examine dependence among tests and the effect of
reusing the testing sample for screening.

\subsection{Simulation Model and Performance Measures}
\label{sec:simulation-design}

Let $I_0$ be the set of true-null indices. Independently
across hypotheses, we generate
\[
U_i=\eta_i+\varepsilon_i,\qquad
Z_i=\delta_i+\xi_i,
\]
where $\varepsilon_i$ and $\xi_i$ are independent standard
normal variables. The testing and screening $p$-values are
\[
P_i=2\Phi(-|Z_i|),\qquad
\widetilde P_i=1-\Phi(U_i).
\]
For $i\in I_0$, we set $\eta_i=\delta_i=0$. For the nonnull
hypotheses, half have testing shift $\delta_i=2.5$ and half
have shift $\delta_i=4$. We use $m=1{,}000$ hypotheses in
the experiments reported below.

To vary screening quality while holding the testing effects
fixed, we set $\eta_i=c_i|\delta_i|$. Under uninformative
screening, $c_i=0$ for all nonnull hypotheses. Under weak,
moderately informative, and strongly informative screening,
$c_i$ is $0.15$, $0.6$, and $1.2$, respectively, for all
nonnull hypotheses. Under incomplete screening, half of the
nonnull hypotheses at each testing effect size have $c_i=0.6$
and the other half have $c_i=0$. The latter signals remain
detectable by the formal test, but have the same screening
distribution as true nulls.

The two-family procedures use the selected family
\[
S=\{i:\widetilde P_i<\lambda_0\}
 =\{i:U_i>\Phi^{-1}(1-\lambda_0)\}.
\]
The parameter $\lambda_0$ is the probability of selecting
a true null. The proportion selected in a simulated dataset
also depends on the prevalence and screening shifts of the
nonnull hypotheses. We use $\lambda_0=0.20$ in the main
comparisons. Selected scenarios also use more stringent
cutoffs to examine recovery after screening. The blockwise
procedures order hypotheses by decreasing $U_i$ and divide
the ranking into equal-sized blocks.

We estimate the familywise error rate (FWER) by the fraction
of replications with at least one false rejection. For each
nonnull scenario, power is the mean fraction of \emph{all}
false nulls rejected. Thus, a false null excluded by screening
still contributes to the denominator. We also use the mean
number of true rejections by family or block to identify
where an overall power gain occurs. With $10{,}000$ and
$20{,}000$ replications, the Monte Carlo standard errors of an
estimated FWER near $0.05$ are approximately $0.22$ and $0.15$
percentage points, respectively.

\subsection{Empirical FWER Under Independence}
\label{sec:sim-main-fwer}

Table~\ref{tab:sim-main-fwer} summarizes empirical FWER at
$\alpha=0.05$. The global-null rows use all true nulls.
The blockwise ranges cover both global-null and nonnull
settings across the block counts considered. The two individual
nonnull settings illustrate the calibration of the ordinary
and adaptive Bonferroni procedures used in the power comparisons.

\begin{table}[!htbp]
\centering
\small
\setlength{\tabcolsep}{4pt}
\renewcommand{\arraystretch}{1.12}
\caption{Selected empirical FWER estimates in the main
simulations at $\alpha=0.05$.}
\label{tab:sim-main-fwer}
\begin{tabular}{@{}p{0.44\linewidth}p{0.35\linewidth}r@{}}
\hline
\textbf{Procedure} & \textbf{Simulation setting} & \textbf{FWER (\%)} \\
\hline
\multicolumn{3}{@{}l@{}}{\textit{Two-family comparisons}} \\[2pt]
Original two-family weighted rule
  & Global null & $4.63$ \\
Original two-family weighted rule
  & Nonnull scenarios & $3.41$--$5.03$ \\
Two-stage gatekeeping
  & Global null, $\gamma=0$ & $4.46$ \\
Adaptive two-stage Bonferroni
  & Moderate screening, $20\%$ false nulls & $4.88$ \\
Screened Bonferroni
  & Moderate screening, $20\%$ false nulls & $2.42$ \\
\hline
\multicolumn{3}{@{}l@{}}{\textit{Blockwise comparisons}} \\[2pt]
Equal-allocation adaptive Bonferroni
  & Main scenarios and block counts & $4.08$--$4.97$ \\
Screening-weighted ordinary Bonferroni
  & Main scenarios and block counts & $1.10$--$4.78$ \\
Screening-weighted adaptive Bonferroni
  & Main scenarios and block counts & $2.29$--$4.96$ \\
Screening-weighted ordinary Bonferroni
  & Strong screening, $20\%$ false nulls, ten blocks & $1.18$ \\
Screening-weighted adaptive Bonferroni
  & Strong screening, $20\%$ false nulls, ten blocks & $2.29$ \\
\hline
\end{tabular}
\end{table}

The largest estimate for the original two-family weighted rule
is $5.03\%$, only $0.03$ percentage points above the nominal
level and less than one Monte Carlo standard error away.
In the two settings that hold the screening and allocation fixed,
the adaptive denominator yields higher empirical FWER than the
ordinary denominator ($4.88\%$ versus $2.42\%$ under moderate
screening and $2.29\%$ versus $1.18\%$ under strong screening
with ten blocks).

\subsection{Two-Family Procedures}

In the main experiment, we compare adaptive two-stage Bonferroni,
selective two-stage gatekeeping, and data-driven weighted selective
testing with full-family Holm and screened Bonferroni. Screened
Bonferroni applies the ordinary Bonferroni cutoff to the same
selected family as adaptive two-stage Bonferroni. This comparison
isolates the effect of the adaptive denominator. A separate
experiment compares both procedures with screened Holm, which
applies ordinary Holm to the same selected family.

In the main experiment, all procedures are applied to the same
$10{,}000$ simulated datasets within each scenario. The adaptive
procedures use $\lambda=0.5$ in the testing denominator, and the
weighted procedure uses midpoint cutoffs on the screening
$p$-value scale. Gatekeeping uses $\gamma=0$, with Bonferroni
testing in the primary family and ordinary Holm testing in the
secondary family at the transferred level.

\paragraph{Main comparison and effect of reserving level.}
The original screening-based allocation can assign zero level
to the nonselected family. We examine a variant that reserves
$10\%$ of the overall level for allocation in proportion to family
size. For family $F_g$ of size $m_g$, the reserve variant replaces
the original share $a_g$ with
\[
a_g^{\mathrm{res}}=0.9a_g+0.1\frac{m_g}{m}.
\]
The reserve gives every nonempty family a positive share.
The modified shares depend only on the screening vector and
satisfy the conditions of Theorem~\ref{thm:weighted-selective}.

\begin{table}[t]
\centering
\caption{Empirical power (\%) of the two-family procedures and
the full-family Holm and screened Bonferroni benchmarks.
Gatekeeping uses $\gamma=0$. The screening cutoff is
$\lambda_0=0.20$ except in the two stringent settings, which
use $\lambda_0=0.05$ for incomplete screening and
$\lambda_0=0.02$ for strong screening. The reserve variant
allocates $10\%$ of the overall level in proportion to family
size. Paired power differences in the text are computed before
rounding.}
\label{tab:sim-two-family}
\small
\setlength{\tabcolsep}{3pt}
\begin{tabular}{@{}lrrrrrrr@{}}
\hline
& \multicolumn{1}{c}{False}
& \multicolumn{1}{c}{Full}
& \multicolumn{1}{c}{Screened}
& \multicolumn{1}{c}{Two-stage}
& \multicolumn{1}{c}{Gatekeeping}
& \multicolumn{1}{c}{Weighted}
& \multicolumn{1}{c}{Weighted} \\
Screening
& \multicolumn{1}{c}{nulls (\%)}
& \multicolumn{1}{c}{Holm}
& \multicolumn{1}{c}{Bonferroni}
& \multicolumn{1}{c}{adaptive}
& \multicolumn{1}{c}{($\gamma=0$)}
&
& \multicolumn{1}{c}{with reserve} \\
\hline
Uninformative         & 20 & 27.28 &  7.54 &  7.85 & 19.64 & 21.30 & 25.45 \\
Weak                  & 20 & 27.23 & 14.33 & 15.31 & 24.80 & 25.01 & 27.22 \\
Moderate              &  5 & 26.93 & 33.31 & 34.51 & 34.39 & 33.96 & 34.21 \\
Moderate              & 20 & 27.26 & 31.16 & 35.49 & 32.67 & 35.88 & 35.84 \\
Incomplete            & 20 & 27.18 & 19.79 & 21.68 & 27.86 & 26.35 & 29.11 \\
Incomplete, stringent & 20 & 27.25 & 16.24 & 18.74 & 28.93 & 26.77 & 29.42 \\
Strong, stringent     & 20 & 27.24 & 36.67 & 53.17 & 37.10 & 53.03 & 52.49 \\
\hline
\end{tabular}
\end{table}

Across the scenarios in Table~\ref{tab:sim-two-family},
adaptive two-stage Bonferroni gains $0.32$ to $16.49$
percentage points over screened Bonferroni. The gain is
$4.32$ points under moderate screening with $20\%$ false nulls
and $16.49$ points under stringent strong screening, with
paired Monte Carlo standard errors of $0.02$ and $0.04$
points, respectively. Under incomplete screening with
$\lambda_0=0.20$, gatekeeping attains $27.86\%$ power,
compared with $21.68\%$ for adaptive two-stage Bonferroni
and $27.18\%$ for full-family Holm.

Under incomplete screening with $\lambda_0=0.20$, the
original weighted rule assigns an average of $91.0\%$
of the overall level to the selected family. In $33.9\%$
of replications, the nonselected family contains at least
one false null and receives zero level. The reserve raises
power from $26.35\%$ to $29.11\%$ in this setting and from
$26.77\%$ to $29.42\%$ under stringent incomplete screening.
Under stringent strong screening, the reserve reduces
power from $53.03\%$ to $52.49\%$.

\paragraph{Comparison with screened Holm.}
Screened Holm provides a step-down benchmark within the
same selected family. We use $30{,}000$ paired replications
in a separate design with $20\%$ false nulls, testing shift
$\delta_i=3.5$ and screening shift $\eta_i=1.5$ for each
false null, and screening cutoff $\lambda_0=0.20$.
Screened Bonferroni, screened Holm, and adaptive two-stage
Bonferroni attain power of $29.26\%$, $30.87\%$, and
$34.06\%$, respectively, with corresponding empirical FWER
estimates of $2.54\%$, $3.12\%$, and $4.61\%$. Thus, at
the common nominal level of $0.05$, screened Holm improves
on screened Bonferroni, and adaptive two-stage Bonferroni
gains a further $3.19$ percentage points over screened Holm.
The adaptive rule also has empirical FWER closer to the
nominal level in this design.

\paragraph{Recycling and primary truncation.}
The recycling and truncation analyses use separate Monte Carlo
samples from the main comparison and from each other. Under
stringent incomplete screening, gatekeeping with $\gamma=0$
makes the same primary rejections as screened Bonferroni.
Secondary testing raises power from $16.25\%$ to $28.91\%$
in the recycling experiment. In the truncation experiment,
increasing $\gamma$ improves power under stringent strong
screening and reduces it under stringent incomplete screening,
where the loss of secondary discoveries outweighs the gain
in primary discoveries. Appendix~\ref{app:sim-two-family}
reports the designs and detailed results.

\subsection{Blockwise Adaptive and Weighted Procedures}

We compare three rules on the same $K\in\{2,5,10\}$ equal-sized
rank blocks in each of $10{,}000$ replications per scenario.
Equal-allocation adaptive Bonferroni assigns level $\alpha/K$
to each block. Screening-weighted ordinary Bonferroni uses
shares $a_\ell$ from the midpoint allocation rule and tests at
cutoff $\alpha a_\ell/|B_\ell|$ within $B_\ell$. Screening-weighted
adaptive Bonferroni uses the same shares and replaces $|B_\ell|$
with the estimated true-null count, using $\lambda=0.5$. A block
receiving zero level makes no rejections. Comparing the two
weighted rules isolates the effect of changing the denominator.
Comparing the two adaptive rules isolates the effect of changing
the allocation. Pooled adaptive Bonferroni and the two-family
weighted rule at $\lambda_0=0.20$ provide reference points.

\begin{table}[t]
\centering
\caption{Power (\%) for the pooled, two-family, and blockwise
comparisons. The pooled adaptive and two-family weighted estimates
are reported once per scenario.}
\label{tab:sim-blockwise}
\small
\setlength{\tabcolsep}{3pt}
\begin{tabular}{@{}lrrrlrrr@{}}
\hline
& False & Pooled & Two-family & & \multicolumn{3}{c}{Blockwise power} \\
\cline{6-8}
Screening & nulls (\%) & adaptive & weighted & Blockwise method
          & $K=2$ & $K=5$ & $K=10$ \\
\hline
Uninformative & 5 & 27.20 & 20.47 & Equal adaptive    & 27.19 & 27.18 & 27.17 \\
              &   &       &       & Weighted ordinary & 21.14 & 15.31 & 14.08 \\
              &   &       &       & Weighted adaptive & 21.37 & 15.47 & 14.22 \\
\hline
Moderate      & 5 & 27.11 & 33.96 & Equal adaptive    & 27.38 & 27.96 & 28.65 \\
              &   &       &       & Weighted ordinary & 28.87 & 30.40 & 29.88 \\
              &   &       &       & Weighted adaptive & 29.47 & 31.64 & 31.86 \\
\hline
Moderate      & 20 & 28.22 & 35.90 & Equal adaptive    & 29.60 & 32.49 & 34.46 \\
              &    &       &       & Weighted ordinary & 30.15 & 31.50 & 30.08 \\
              &    &       &       & Weighted adaptive & 33.04 & 37.62 & 37.98 \\
\hline
Strong        & 20 & 28.21 & 38.78 & Equal adaptive    & 29.93 & 41.00 & 45.28 \\
              &    &       &       & Weighted ordinary & 31.00 & 35.81 & 35.62 \\
              &    &       &       & Weighted adaptive & 34.29 & 51.80 & 54.43 \\
\hline
Moderate      & 50 & 31.06 & 38.47 & Equal adaptive    & 36.33 & 39.91 & 39.94 \\
              &    &       &       & Weighted ordinary & 28.95 & 29.20 & 27.64 \\
              &    &       &       & Weighted adaptive & 38.83 & 42.51 & 40.45 \\
\hline
\end{tabular}

\smallskip
\begin{minipage}{\linewidth}
\footnotesize
\textit{Note.} Equal adaptive denotes equal-allocation adaptive
Bonferroni. The two weighted blockwise methods use the same
screening-based shares and differ only in the Bonferroni denominator.
\end{minipage}
\end{table}

With strong screening and $20\%$ false nulls,
Table~\ref{tab:sim-blockwise} shows an increase from
$28.21\%$ power for pooled adaptive Bonferroni to
$45.28\%$ for ten blocks with equal allocation.
On those ten blocks, screening-weighted ordinary and adaptive
Bonferroni achieve $35.62\%$ and $54.43\%$ power.
With the partition and allocation held fixed, the adaptive
denominator changes power by $18.81$ percentage points
(paired Monte Carlo standard error $0.03$ points).
Under moderate screening with $20\%$ false nulls and five blocks,
the average false-null proportion declines from $68.6\%$
in the first block to $0.8\%$ in the last. Screening-based
weighting assigns $73.2\%$ of the level to the first block
on average and increases mean true rejections there from
$53.98$ to $68.04$ under the common adaptive rule.
Under uninformative screening, equal allocation performs about
as well as pooled adaptive Bonferroni and screening-based weighting
reduces power.

The comparison with the two-family weighted rule is sensitive
to the screening cutoff. In a separate paired experiment under
strong screening with $20\%$ false nulls, tightening the
two-family cutoff from $\lambda_0=0.20$ to $\lambda_0=0.02$
increased the power of the two-family weighted rule from
$38.68\%$ to $52.94\%$. The ten-block weighted rule attained
$54.34\%$ power, and its advantage narrowed from $15.65$ to
$1.40$ percentage points. These differences were computed
before rounding.

In a separate experiment with incomplete screening, reserving
part of the overall level for equal allocation increased the
power of the five-block weighted rule. Appendix~\ref{app:sim-blockwise}
reports both sensitivity analyses. Appendix~\ref{app:blockwise-gatekeeping}
reports the blockwise gatekeeping experiment.

\subsection{Dependence Among Tests}
\label{sec:sim-dependence}

We introduce Gaussian block and common-factor dependence among
the tests while keeping the screening vector independent of the
testing vector. True-null testing $p$-values therefore remain
super-uniform conditional on screening. The gatekeeping guarantee
continues to apply in this design. Dependence relaxes the
conditional independence assumption used for the adaptive
adjustments. Appendix~\ref{app:sim-dependence} gives the design
and the full nonnull results.

\begin{table}[t]
\centering
\caption{Empirical FWER (\%) under the global null at
$\alpha=0.05$. The two-family gatekeeping procedure uses
Bonferroni in the primary family and Holm in the secondary
family. Both five-block procedures use adaptive Bonferroni
within blocks.}
\label{tab:sim-dependence-fwer}
\small
\setlength{\tabcolsep}{4pt}
\begin{tabular}{lcrrrrrr}
\hline
& & Full & Gate- & Two-stage & Two-family
& \multicolumn{2}{c}{Five blocks}\\
Dependence & $\rho$ & Holm & keeping & adaptive & weighted
& Equal & Weighted \\
\hline
Independent   & 0   & 4.53 & 4.75 & 4.71 & 4.58 & 4.51 & 4.52 \\
Block         & 0.3 & 4.62 & 4.84 & 4.95 & 4.86 & 4.76 & 4.80 \\
Block         & 0.6 & 3.66 & 4.31 & 4.49 & 3.99 & 3.86 & 4.13 \\
Common factor & 0.3 & 3.40 & 4.12 & 5.57 & 4.98 & 4.86 & 5.14 \\
Common factor & 0.6 & 1.37 & 1.88 & 5.63 & 5.04 & 4.76 & 5.22 \\
\hline
\end{tabular}
\end{table}

Under the global null, full-family Holm and gatekeeping remain
below $5\%$ in all settings in Table~\ref{tab:sim-dependence-fwer}.
With a common factor, adaptive two-stage Bonferroni reaches
$5.57\%$ and $5.63\%$ at $\rho=0.3$ and $0.6$, respectively.
Both exceed $5\%$ by more than two Monte Carlo standard errors.
With $20\%$ false nulls, the power rankings are stable across the
dependence settings within each screening scenario. Five-block
weighted testing has the highest power under moderate screening,
while five-block equal allocation leads under incomplete
screening (Tables~\ref{tab:sim-dependence-power}
and~\ref{tab:sim-dependence-fwer-nonnull}).

\subsection{Same-Sample Screening Under Dependence}
\label{sec:sim-same-sample}

To examine data reuse as in the HIV microarray application, we
compare variance screening on the testing sample with screening
on an independent copy in a two-sample Gaussian design with four
observations per group. The two screens have the same marginal
distribution and use the same testing $p$-values within each
replication. Appendix~\ref{app:sim-same-sample} gives the design
and power results.

\begin{table}[t]
\centering
\caption{Empirical FWER (\%) for independent-copy and
same-sample screening. Each entry gives independent-copy
screening followed by same-sample screening. Full-family
Holm uses the same testing $p$-values in both designs.}
\label{tab:sim-same-sample-fwer}
\small
\setlength{\tabcolsep}{3pt}
\begin{tabular}{lcrrrrrr}
\hline
& & Full & Gate- & Two-stage & Two-family
& \multicolumn{2}{c}{Five blocks}\\
False nulls & $\rho$ & Holm & keeping & adaptive & weighted
& Equal & Weighted\\
\hline
$0\%$ & $0$   & 4.73 & 4.96 / 4.82 & 4.96 / 4.80
                  & 4.67 / 4.77 & 4.74 / 4.76 & 4.92 / 4.79\\
$0\%$ & $0.6$ & 3.67 & 4.04 / 3.33 & 8.21 / 8.65
                  & 7.73 / 7.93 & 7.82 / 8.02 & 7.80 / 7.56\\
$20\%$ & $0$   & 4.14 & 2.53 / 2.52 & 4.75 / 4.81
                  & 4.76 / 4.88 & 4.99 / 5.06 & 4.49 / 4.74\\
$20\%$ & $0.6$ & 2.93 & 1.87 / 1.81 & 6.76 / 8.44
                  & 6.94 / 7.75 & 7.48 / 7.65 & 7.03 / 7.58\\
\hline
\end{tabular}
\end{table}

Under feature independence, empirical FWER is close to or below
$5\%$ for both screening designs. At $\rho=0.6$, all four adaptive
procedures exceed $5\%$ under the global null with either screen.
With $20\%$ false nulls, reusing the testing sample increases
empirical FWER from $6.76\%$ to $8.44\%$ for adaptive two-stage
Bonferroni and from $6.94\%$ to $7.75\%$ for two-family weighted
testing. Full-family Holm and gatekeeping stay below $5\%$ in
the settings examined. The gatekeeping guarantee applies to the
independent-copy design. Its same-sample results are empirical.

In the correlated settings, the larger fractions of false nulls
rejected by the adaptive procedures occur alongside elevated
FWER. The ordinary gatekeeping procedure has power of $3.02\%$
with independent-copy screening and $3.61\%$ with same-sample
screening, with empirical FWER of $1.87\%$ and $1.81\%$,
respectively (Table~\ref{tab:sim-same-sample-power}).

\subsection{Summary}

With informative screening, finer rank partitions can improve
power, and screening-based weights can provide a further gain.
When the screen misses some signals, recycling or reserving
level for later families can recover discoveries. The dependence
experiments qualify these power comparisons by showing that
conditional independence can matter for adaptive adjustments,
even when each true-null testing $p$-value is valid conditional
on screening.
\section{Real Data Application}
\label{sec:real-data}

\subsection{HIV Microarray Data}

We use the HIV microarray data analyzed by \citet{lynch2017control}
to examine how screening, adaptive multiplicity adjustment, and
level recycling affect rejection sets in a common application.
The data come from a study of gene expression in CD4$^+$ T-cell
lines \citep{vantwout2003cellular}. The public \texttt{hiv} dataset
in the \texttt{rvalues} R package contains an estimated difference
in mean expression and its pooled standard error for each of
7,680 features, with four samples per group.

\paragraph{Screening and testing statistics.}
Let $d_i$ denote the estimated difference between the two group
means for feature $i$, and let $e_i$ denote its pooled standard
error. With four samples per group, the within-group and
between-group sums of squares are $12e_i^2$ and $2d_i^2$,
respectively. We reconstruct the total sum of squares about
the grand mean and the two-sided pooled $t$-test $p$-value as
\[
U_i=12e_i^2+2d_i^2,\qquad
T_i=\frac{d_i}{e_i},\qquad
P_i=2F_{t_6}(-|T_i|),
\]
where $F_{t_6}$ is the distribution function of a $t$ random
variable with six degrees of freedom. The total sum of squares
is the ordering statistic used by \citet{lynch2017control}.
As a reproducibility check, the transformed scores
$\Phi^{-1}\{F_{t_6}(T_i)\}$ agreed with the entries of
\texttt{locfdr::hivdata} in the same row order, with a maximum
absolute difference below $7\times10^{-10}$.

\subsection{Analysis Design}

We rank the features by decreasing $U_i$, breaking ties by row
index. The main analysis includes all 7,680 features and uses
$\alpha=0.10$. We also report results at $\alpha=0.05$ for
comparison with the simulations. All adaptive procedures use
$\lambda=0.5$. The screening sizes and block counts are examined
as exploratory choices.

\paragraph{Two-family and blockwise comparisons.}
For a given primary family size $k$, the top $k$ features form
$F_1$ and the remaining features form $F_2$. In the full-data
analysis, we use $k=500$ for the main illustration and also
examine $k\in\{250,1000,1536,2000\}$. We compare screened
Bonferroni, adaptive two-stage Bonferroni, selective gatekeeping,
and two-family weighted selective testing. Gatekeeping uses
Bonferroni in $F_1$ and Holm in $F_2$, corresponding to
$\gamma=0$. The level transferred to $F_2$ is
$\alpha_2=\alpha|\mathcal R_1|/k$, where $\mathcal R_1$ is
the primary rejection set.

For the blockwise comparison, we form $K\in\{2,5,10\}$
equal-sized blocks from the same ranking. We compare equal
allocation and screening-based allocation on the same
partition. Both rules use adaptive Bonferroni within blocks
that receive positive level. Full-family Holm and pooled
adaptive Bonferroni serve as benchmarks.

\paragraph{Sensitivity to prefiltering.}
We repeat the analysis on the top 200 and top 500 features ranked
by $U_i$. Within each retained set, the top $20\%$ form $F_1$,
and the rest form $F_2$. The resulting family sizes are $(40,160)$
and $(100,400)$, respectively. For each retained set, we recompute
the partitions, allocation shares, and multiplicity adjustments,
and apply both Holm and pooled adaptive Bonferroni as benchmarks.
The retained-set analysis with 500 features has a different
partition from the full-data analysis with $k=500$, where
$F_2$ contains 7,180 features.

\paragraph{Screening-based allocation.}
Let $I^\star$ be the set of features included in a given
analysis and let $m^\star=|I^\star|$. We use a common working
scale for the screening statistics,
\[
\widehat s^2
=\frac{\operatorname{median}_{i\in I^\star}(U_i)}
       {q_{0.5}(\chi^2_7)},
\qquad
\widetilde P_i=1-F_{\chi^2_7}(U_i/\widehat s^2),
\]
where $F_{\chi^2_7}$ is the chi-square distribution function
with seven degrees of freedom and $q_{0.5}(\chi^2_7)$ is
its median. Write $\widetilde P_{[j]}$ for the score at
position $j$ in the screening ranking. If $b_g$ is the last
position in group $G_g$, the boundary between adjacent groups
is $(\widetilde P_{[b_g]}+\widetilde P_{[b_g+1]})/2$.
The outer boundaries are 0 and 1. Let $v_g$ denote the
midpoint of the resulting interval for $G_g$. We compute
\[
s_g=
\left[
1-\frac{2}{|G_g|}
  \sum_{i\in G_g}\mathbf{1}\{\widetilde P_i>v_g\}
\right]_+,
\qquad [x]_+=\max(x,0).
\]
The share is $a_g=s_g/\sum_h s_h$ when the denominator is
positive and $a_g=|G_g|/m^\star$ otherwise. Each group with
a positive share is tested by adaptive Bonferroni at level
$\alpha a_g$. Because the groups are formed by rank and
the common scale is estimated from the included features,
we use $s_g$ as an allocation score. The common working scale
can differ from the feature-specific variances, so the screening
scores need not be uniform under the null.

\subsection{Results}

\paragraph{Full-data analysis.}
At $\alpha=0.10$, full-family Holm and pooled adaptive
Bonferroni each reject 13 hypotheses. All 13 Holm rejections
are among the top 250 features. At $k=500$, screened
Bonferroni and all three proposed two-family procedures
reject the same 17 hypotheses, including the 13 Holm
rejections. Thus, ordinary screened Bonferroni already
produces the four additional rejections relative to Holm.

\begin{table}[t]
\centering
\caption{Two-family results with all 7,680 features eligible
for testing at $\alpha=0.10$. Gatekeeping has the same
primary rejection count as screened Bonferroni.}
\label{tab:hiv-two-family}
\small
\setlength{\tabcolsep}{4pt}
\begin{tabular}{rrrrrr}
\hline
& Screened & Two-stage & \multicolumn{2}{c}{Gatekeeping} & Two-family \\
$k$ & Bonferroni & adaptive & $F_2$ rejections &
Transferred level & weighted \\
\hline
250   & 17 & 17 & 0 & $0.00680$  & 17 \\
500   & 17 & 17 & 0 & $0.00340$  & 17 \\
1,000 & 16 & 15 & 0 & $0.00160$  & 15 \\
1,536 & 15 & 13 & 0 & $0.000977$ & 13 \\
2,000 & 13 & 13 & 0 & $0.000650$ & 13 \\
\hline
\end{tabular}
\end{table}

At $k=500$, gatekeeping transfers $0.00340$ to the 7,180
hypotheses in $F_2$. The first Holm cutoff in that family is
$4.74\times10^{-7}$, whereas its smallest $p$-value is
$7.55\times10^{-5}$. No secondary rejections occur at any
split in Table~\ref{tab:hiv-two-family}. At $k=1000$ and
$k=1536$, adaptive Bonferroni yields a stricter cutoff and
fewer rejections than screened Bonferroni. The weighted
rule gives $F_2$ zero level at all five splits and therefore
coincides with adaptive two-stage Bonferroni.

Table~\ref{tab:hiv-blockwise} compares equal and screening-based
allocation on the same rank partitions. With ten blocks,
weighting increases the share of the first block from $10\%$
to $51.5\%$ and the total rejection count from 13 to 14.
Both rules retain all 13 full-family Holm rejections. All
blockwise rejections at $\alpha=0.10$ occur in the first block.

\begin{table}[t]
\centering
\caption{Blockwise adaptive Bonferroni results with all
7,680 features at $\alpha=0.10$. All rejections occur in
the first block.}
\label{tab:hiv-blockwise}
\small
\setlength{\tabcolsep}{5pt}
\begin{tabular}{rrrrr}
\hline
& Features & Equal-allocation & Weighted & Weighted share \\
$K$ & per block & adaptive & adaptive & of block 1 \\
\hline
2  & 3,840 & 13 & 13 & $100.0\%$ \\
5  & 1,536 & 13 & 13 & $78.7\%$  \\
10 & 768   & 13 & 14 & $51.5\%$  \\
\hline
\end{tabular}
\end{table}

At $\alpha=0.05$, full-family Holm and pooled adaptive
Bonferroni each reject 10 hypotheses. With $k=500$, screened
Bonferroni and all three two-family procedures each reject
16 hypotheses. With ten blocks, equal and screening-based
allocation yield 10 and 13 rejections, respectively, all in
the first block.

\paragraph{Prefiltering sensitivity analysis.}
Both retained sets include all hypotheses rejected by full-family
Holm at the corresponding level. Gatekeeping yields secondary
rejections at both prefiltering cutoffs
(Table~\ref{tab:hiv-prefilter-two-family}). At $\alpha=0.10$ in the
top-200 analysis, gatekeeping rejects 13 of 40 primary hypotheses
and transfers $0.0325$ to the 160 secondary hypotheses, yielding
four secondary rejections. In the top-500 analysis, gatekeeping
yields one secondary rejection at each level. Retained-set Holm
matches or exceeds the total gatekeeping rejection count in every
comparison. The two-family weighted method assigns zero level to
$F_2$ in both retained sets.

\begin{table}[t]
\centering
\caption{Two-family results after retaining the top 200 or
500 features by overall variation. Holm and pooled adaptive
Bonferroni are applied to the retained set. Gatekeeping
entries give primary plus secondary rejections.}
\label{tab:hiv-prefilter-two-family}
\small
\setlength{\tabcolsep}{3pt}
\begin{tabular}{rrrrrrrr}
\hline
Features & & Retained-set & Pooled & Screened & Two-stage &
Gatekeeping & Two-family \\
retained & $\alpha$ & Holm & adaptive & Bonferroni & adaptive &
$F_1+F_2$ & weighted \\
\hline
200 & 0.05 & 17 & 17 & 13 & 13 & $13+2$ & 13 \\
200 & 0.10 & 17 & 17 & 13 & 13 & $13+4$ & 13 \\
500 & 0.05 & 16 & 16 & 15 & 15 & $15+1$ & 15 \\
500 & 0.10 & 18 & 17 & 15 & 15 & $15+1$ & 15 \\
\hline
\end{tabular}
\end{table}

Table~\ref{tab:hiv-prefilter-blockwise} gives the corresponding
blockwise results. On these retained sets, weighting either
matches or reduces the rejection count relative to equal
allocation on the same partition. The one-rejection gain
from weighting in the full-data ten-block comparison therefore
does not persist under either prefilter.

\begin{table}[t]
\centering
\caption{Blockwise results after prefiltering. Each cell gives
rejection counts under equal and screening-weighted allocation
on the same partition, in that order.}
\label{tab:hiv-prefilter-blockwise}
\small
\begin{tabular}{rrrrr}
\hline
Features retained & $\alpha$ & $K=2$ & $K=5$ & $K=10$ \\
\hline
200 & 0.05 & 17 / 15 & 16 / 15 & 16 / 16 \\
200 & 0.10 & 17 / 17 & 17 / 15 & 17 / 16 \\
500 & 0.05 & 16 / 14 & 16 / 14 & 16 / 15 \\
500 & 0.10 & 17 / 16 & 17 / 16 & 18 / 17 \\
\hline
\end{tabular}
\end{table}

\paragraph{Interpretation and scope.}
The four additional rejections at the main full-data split are
already obtained by screened Bonferroni. Recycling yields secondary
rejections only in the prefiltered comparisons. The blockwise
comparison also depends on the eligible family. Screening-based
weighting yields one additional rejection with ten blocks in the
full-data analysis at $\alpha=0.10$, while equal allocation yields
at least as many rejections as weighting in every prefiltered
comparison.

For an individual feature, under independent Gaussian sampling
with equal group variances, the total sum of squares and pooled
$t$-statistic are independent under the null. For dependent
features, conditional super-uniformity given the full screening
vector requires a separate justification. The adaptive and
weighted procedures also use conditional independence of the
testing $p$-values in their FWER guarantees. The same-sample
simulations in Section~\ref{sec:sim-same-sample} illustrate the
importance of these conditions. We therefore interpret the
screening-guided results, including Holm on the prefiltered sets,
as exploratory comparisons of rejection sets and level allocations.
Holm applied to all 7,680 features controls the FWER under
arbitrary dependence when the marginal $p$-values are valid.
\section{Concluding Remarks}

We developed three screening-guided procedures for strong
familywise error rate (FWER) control. Adaptive two-stage
Bonferroni estimates the true-null count in the selected family.
Selective gatekeeping uses truncated Holm rejections in the
selected family to determine the level available for Holm testing
in the nonselected family. The data-driven weighted procedure
allocates level using the screening statistics and applies
adaptive Bonferroni within each family receiving a positive share,
so the nonselected family can be tested even without primary
rejections.

The simulations show that the benefits of adaptation, weighting,
and recycling depend on where signals fall in the screening
ranking. Comparisons on the same rank partition show that
estimating the true-null count within each block can improve
power with the allocation shares held fixed. Screening-based
weighting can provide a further gain when signals are concentrated
in the leading blocks, while a reserve can preserve testing
opportunities for lower-ranked signals. Under strong screening,
tightening the binary cutoff substantially reduced the power
advantage of the ten-block weighted procedure over its two-family
counterpart, showing that the choice of cutoff matters when
assessing the benefit of a finer partition.

In the exploratory HIV microarray analysis, screened Bonferroni
accounted for all four additional rejections relative to full-family
Holm at the main full-data split. Gatekeeping yielded secondary
rejections in the prefiltered analyses, where retained-set Holm
matched or exceeded its total rejection count in every comparison.
Screening-based weighting yielded one additional rejection relative
to equal allocation in the ten-block full-data comparison at
$\alpha=0.10$. Equal allocation matched or exceeded the weighted
rejection count in every prefiltered comparison.

Under their respective assumptions, the procedures provide
finite-sample strong FWER control conditional on the full screening
vector and hence unconditionally. Conditional super-uniformity of
the true-null testing $p$-values suffices for gatekeeping with
truncated Holm in the nonterminal families and ordinary Holm in
the terminal family. The adaptive and weighted procedures also
require conditional independence of the testing $p$-values for
their guarantees. With dependent features, validity conditional
on a feature's own screening statistic leaves open whether its
$p$-value is valid conditional on the full screening vector.

\paragraph{Future directions.}
Extending the adaptive procedures to dependent tests requires a
within-family adaptive FWER bound under conditional dependence.
Another direction is to choose block sizes and allocation shares
that distinguish groups with different signal concentrations while
limiting the variability of true-null count estimates in small
blocks. These choices may depend on the screening statistics.
Tuning them using the testing $p$-values would require accounting
for that use in the error-control argument. Smooth weighting may
also be useful when testing priorities vary gradually along the
screening ranking.

\section*{Statements and Declarations}

\paragraph{Competing interests.}
The authors declare that they have no competing interests.

\paragraph{Funding.}
The authors received no funding for this work.

\paragraph{Data availability.}
The HIV microarray data analyzed in this study are publicly
available as the \texttt{hiv} dataset in the \texttt{rvalues}
R package (\url{https://CRAN.R-project.org/package=rvalues}).
Scenario-level simulation outputs are included in the
supplementary materials.

\paragraph{Code availability.}
The supplement provides Python scripts and outputs for the main
two-family and blockwise simulations and the gatekeeping recycling
and truncation experiments. The README maps the reported tables
to the corresponding scripts, seeds, and outputs. The supplement
also includes R code for the HIV microarray analysis and an R
implementation of the simulation designs. The R simulations use a
separate random-number stream and may yield different Monte Carlo
estimates.
\appendix

\section{Proofs of the Main Results}
\label{app:proofs-main-results}

\subsection{Adaptive selective Bonferroni}
\label{app:proof-adaptive-selective-bonferroni}

\begin{proof}[Proof of Theorem~\ref{thm:adaptive-selective-bonferroni}]
Conditional on $\mathbf U$, the family $G$ and the testing
level $\beta$ are fixed. Let $G_0=G\cap I_0$ and $k=|G_0|$.
The conditional error probability is zero if $k=0$ or
$\beta=0$. Otherwise, for each $i\in G_0$, define
\[
Q_G^{(-i)}(\lambda)
=\sum_{j\in G\setminus\{i\}}\mathbf{1}\{P_j>\lambda\}.
\]
Since $Q_G^{(-i)}(\lambda)\leq Q_G(\lambda)$, rejection of
$H_i$ implies
\[
P_i\leq
\frac{\beta(1-\lambda)}{Q_G^{(-i)}(\lambda)+1}.
\]
By \textnormal{(C2)}, the cutoff on the right is independent
of $P_i$ conditional on $\mathbf U$. Applying
\textnormal{(C1)} at this cutoff and summing over $i\in G_0$
gives
\[
\Pr\{\text{at least one false rejection in }G\mid\mathbf U\}
\leq
\beta(1-\lambda)\sum_{i\in G_0}
E\!\left[
\frac{1}{Q_G^{(-i)}(\lambda)+1}
\,\middle|\,\mathbf U
\right].
\]

The count $Q_G^{(-i)}(\lambda)$ is at least the sum of the
$k-1$ indicators indexed by $G_0\setminus\{i\}$. These
indicators are independent conditional on $\mathbf U$ by
\textnormal{(C2)}, and each has conditional success
probability at least $1-\lambda$ by \textnormal{(C1)}.
Thus, given $\mathbf U$, the count stochastically dominates
a random variable $Y$ with distribution
$\operatorname{Bin}(k-1,1-\lambda)$. Since
$y\mapsto 1/(y+1)$ is decreasing,
\[
E\!\left[
\frac{1}{Q_G^{(-i)}(\lambda)+1}
\,\middle|\,\mathbf U
\right]
\leq E\!\left[\frac{1}{Y+1}\right]
=\frac{1-\lambda^k}{k(1-\lambda)}.
\]
Substitution gives the conditional bound
$\beta(1-\lambda^k)\leq\beta$. Taking $G=S$ and
$\beta=\alpha$ gives conditional FWER control for adaptive
two-stage Bonferroni. Averaging over $\mathbf U$ gives
unconditional strong FWER control.
\end{proof}

\subsection{Selective two-stage gatekeeping}
\label{app:proof-selective-gatekeeping}

\begin{proof}[Proof of Theorem~\ref{thm:selective-gatekeeping}]
Conditional on $\mathbf U$, the two families are fixed.
If $F_1=\varnothing$, the procedure applies Holm to $F_2$
at level $\alpha$, and its conditional FWER is at most
$\alpha$ by \textnormal{(C1)}. Suppose henceforth that
$F_1\ne\varnothing$.

For $J\subseteq F_1$, define
\[
e_\gamma^*(J)=
\begin{cases}
\displaystyle
\alpha\left\{\gamma+(1-\gamma)\frac{|J|}{m_1}\right\},
    & J\ne\varnothing,\\[6pt]
0, & J=\varnothing.
\end{cases}
\]
This function is nondecreasing under set inclusion. Let
$A_1=F_1\setminus\mathcal R_1$ be the unrejected primary
hypotheses. The transfer rule can be written as
$\alpha_2=\alpha-e_\gamma^*(A_1)$.

Let $T_1$ be the set of true nulls in $F_1$, and let $E_1$
be the event of at least one false rejection in $F_1$.
If $T_1=\varnothing$, this event has probability zero.
Otherwise, write $m_{01}=|T_1|$. The first true null in the
ordered list occurs at position at most $m_1-m_{01}+1$.
Because the truncated Holm critical values are nondecreasing
in the rank, a false rejection in $F_1$ requires its
smallest true-null $p$-value to be at most
\[
\alpha\left\{\frac{\gamma}{m_{01}}
             +\frac{1-\gamma}{m_1}\right\}.
\]
By \textnormal{(C1)} and the union bound, in either case
\[
\Pr(E_1\mid\mathbf U)\leq e_\gamma^*(T_1).
\]

On $E_1^c$, every true primary null remains unrejected, so
$T_1\subseteq A_1$. Monotonicity of $e_\gamma^*$ gives
\[
\alpha_2\leq
\beta^\star:=\alpha-e_\gamma^*(T_1).
\]
The bound $\beta^\star$ is fixed conditional on $\mathbf U$.
Let $E_2(\beta)$ denote the event of at least one false
rejection when Holm is applied to $F_2$ at level $\beta$,
with $E_2(0)=\varnothing$ and $E_2(\beta)=\varnothing$ for
every $\beta$ if $F_2=\varnothing$. Since Holm's rejection
set is nondecreasing in the testing level,
\[
E_1^c\cap E_2(\alpha_2)\subseteq E_2(\beta^\star).
\]
Under \textnormal{(C1)}, Holm controls the conditional FWER
in the fixed family $F_2$ at level $\beta^\star$. It follows
that
\[
\begin{aligned}
\Pr\{E_1\cup E_2(\alpha_2)\mid\mathbf U\}
&\leq \Pr(E_1\mid\mathbf U)
      +\Pr\{E_2(\beta^\star)\mid\mathbf U\}\\
&\leq e_\gamma^*(T_1)+\beta^\star
=\alpha.
\end{aligned}
\]
Averaging over $\mathbf U$ gives unconditional strong FWER
control.
\end{proof}

\subsection{Data-driven weighted selective testing}
\label{app:proof-weighted-selective}

\begin{proof}[Proof of Theorem~\ref{thm:weighted-selective}]
Conditional on $\mathbf U$, the families and their allocation
shares are fixed. For each family with $a_g>0$, apply
Theorem~\ref{thm:adaptive-selective-bonferroni} under
\textnormal{(C1)} and \textnormal{(C2)} at level
$\beta=\alpha a_g$. This gives
\[
\Pr\{\text{at least one false rejection in }F_g\mid\mathbf U\}
\leq \alpha a_g(1-\lambda^{m_{0g}})
\leq \alpha a_g.
\]
A family with $a_g=0$ makes no rejections, so the same upper
bound applies. The union bound gives a conditional FWER of
at most $\alpha(a_1+a_2)=\alpha$. Averaging over $\mathbf U$
gives unconditional strong FWER control.
\end{proof}

\subsection{Blockwise adaptive Bonferroni}
\label{app:proof-blockwise-adaptive}

\begin{proof}[Proof of Theorem~\ref{thm:blockwise-adaptive}]
Conditional on $\mathbf U$, the blocks are fixed. Under
\textnormal{(C1)} and \textnormal{(C2)},
Theorem~\ref{thm:adaptive-selective-bonferroni} applied to
$B_\ell$ at level $\beta=\alpha/K$ gives
\[
\Pr\{\text{at least one false rejection in }B_\ell\mid\mathbf U\}
\leq \frac{\alpha}{K}
      \bigl(1-\lambda^{|B_\ell\cap I_0|}\bigr)
\leq \frac{\alpha}{K}.
\]
Summing over the $K$ blocks by the union bound gives a
conditional FWER of at most $\alpha$. Averaging over
$\mathbf U$ gives unconditional strong FWER control.
\end{proof}

\subsection{Blockwise weighted selective testing}
\label{app:proof-blockwise-weighted}

\begin{proof}[Proof of Theorem~\ref{thm:blockwise-weighted}]
Conditional on $\mathbf U$, both the partition and the
shares $a_\ell$ are fixed. For $a_\ell>0$, apply
Theorem~\ref{thm:adaptive-selective-bonferroni} with
$G=B_\ell$ and $\beta=\alpha a_\ell$. The conditional
probability of at least one false rejection in $B_\ell$
is bounded by $\alpha a_\ell$. The same bound holds when
$a_\ell=0$ because that block makes no rejections.
The union bound gives a conditional FWER of at most
$\sum_{\ell=1}^K\alpha a_\ell=\alpha$. Averaging over
$\mathbf U$ yields unconditional strong FWER control.
\end{proof}

\section{Blockwise Selective Gatekeeping}
\label{app:blockwise-gatekeeping}

Let $B_1,\ldots,B_K$ be an ordered partition into nonempty
blocks determined by the screening vector $\mathbf U$, with
$B_1$ containing the highest-ranked hypotheses. Write
$m_\ell=|B_\ell|$. Assign block $B_\ell$ an initial level
$\alpha w_\ell$, where $w_\ell\geq 0$ and
$\sum_{\ell=1}^K w_\ell=1$. The weights may be prespecified
or determined by $\mathbf U$. For each $\ell<K$, fix a
truncation parameter $\gamma_\ell\in[0,1)$.

\begin{definition}[Blockwise selective gatekeeping procedure]
Set $\alpha_1=\alpha w_1$ and test the blocks in order.
For each $\ell<K$ with $\alpha_\ell>0$, apply truncated
Holm to $B_\ell$ at level $\alpha_\ell$. Compare the ordered
$p$-values with the critical values
\[
c_{\ell j}
=\alpha_\ell\left\{
\frac{\gamma_\ell}{m_\ell-j+1}
+\frac{1-\gamma_\ell}{m_\ell}
\right\},
\qquad j=1,\ldots,m_\ell.
\]
Reject the hypotheses in order until the first $p$-value
exceeds its critical value. Testing then stops within that
block. If $\alpha_\ell=0$, make no rejections in $B_\ell$.

Let $r_\ell$ denote the number of rejections in $B_\ell$.
Set the level for the next block to
\[
\alpha_{\ell+1}
=\alpha w_{\ell+1}+
\begin{cases}
\displaystyle
\alpha_\ell(1-\gamma_\ell)\frac{r_\ell}{m_\ell},
    & 0\leq r_\ell<m_\ell,\\[6pt]
\alpha_\ell, & r_\ell=m_\ell.
\end{cases}
\]
Apply ordinary Holm to the terminal block $B_K$ if
$\alpha_K>0$. The final rejection set is the union of the
blockwise rejection sets.
\end{definition}

Each block receives its initial level even if the preceding
block makes no rejections. If every hypothesis in a block is
rejected, the entire level available to that block is transferred
to the next one. Setting $\gamma_\ell=0$ gives Bonferroni in
$B_\ell$ and transfers the fraction $r_\ell/m_\ell$ of its level.
With $K=2$, $(B_1,B_2)=(F_1,F_2)$, and $(w_1,w_2)=(1,0)$,
the procedure reduces to the two-stage truncated Holm--Holm
procedure when both families are nonempty.

\begin{theorem}\label{thm:blockwise-selective-gatekeeping}
Suppose that the true-null $p$-values are super-uniform
conditional on $\mathbf U$, as specified in \textnormal{(C1)}.
Then blockwise selective gatekeeping strongly controls the
FWER at level $\alpha$, both conditional on $\mathbf U$ and
unconditionally.
\end{theorem}

\begin{proof}
Condition on $\mathbf U$, which fixes the blocks and their
initial weights. For each $\ell<K$, define
\[
f_\ell(J)=
\begin{cases}
\displaystyle
\gamma_\ell+(1-\gamma_\ell)\frac{|J|}{m_\ell},
    & J\ne\varnothing,\\[6pt]
0, & J=\varnothing,
\end{cases}
\qquad J\subseteq B_\ell.
\]
Let $T_\ell$ be the set of true nulls in $B_\ell$. If
$T_\ell$ is nonempty, its smallest $p$-value occurs no later
than position $m_\ell-|T_\ell|+1$ in the ordered list.
Thus, if truncated Holm at a fixed level $b$ rejects a true
null, that $p$-value must satisfy
\[
\min_{i\in T_\ell} P_i
\leq b\left\{
\frac{\gamma_\ell}{|T_\ell|}
+\frac{1-\gamma_\ell}{m_\ell}
\right\}.
\]
Conditional super-uniformity and the union bound give a
conditional error probability of at most $b f_\ell(T_\ell)$.
The same bound holds when $T_\ell$ is empty or $b=0$, since
the error probability is zero in either case.

Let $A_\ell$ denote the set of unrejected hypotheses in
$B_\ell$. The level transferred to the next block is
$\alpha_\ell\{1-f_\ell(A_\ell)\}$. Define
\[
b_1=\alpha w_1,\qquad
b_{\ell+1}
=\alpha w_{\ell+1}+b_\ell\{1-f_\ell(T_\ell)\},
\qquad \ell<K.
\]
These bounds are fixed conditional on $\mathbf U$. Initially,
$\alpha_1=b_1$. If no false rejection has occurred through
$B_\ell$, then $T_\ell\subseteq A_\ell$. Because $f_\ell$ is
nondecreasing under set inclusion, the bound
$\alpha_\ell\leq b_\ell$ implies
\[
\alpha_{\ell+1}
\leq \alpha w_{\ell+1}
    +\alpha_\ell\{1-f_\ell(T_\ell)\}
\leq b_{\ell+1}.
\]
It follows by induction that $\alpha_\ell\leq b_\ell$ whenever
no false rejection has occurred before $B_\ell$.

If the first false rejection occurs in a nonterminal block
$B_\ell$, monotonicity in the testing level implies that
truncated Holm at the fixed level $b_\ell$ also rejects a
true null in that block. The conditional probability of this
event is at most $b_\ell f_\ell(T_\ell)$. If the first false
rejection occurs in the terminal block, the corresponding
bound is $b_K$ by the conditional FWER guarantee of ordinary
Holm. Summing over the possible locations of the first false
rejection gives
\[
\begin{aligned}
\Pr(\text{at least one false rejection}\mid\mathbf U)
&\leq \sum_{\ell=1}^{K-1} b_\ell f_\ell(T_\ell)+b_K\\
&= \sum_{\ell=1}^{K-1}
   \bigl(b_\ell+\alpha w_{\ell+1}-b_{\ell+1}\bigr)+b_K\\
&= \alpha\sum_{\ell=1}^K w_\ell
 = \alpha.
\end{aligned}
\]
Averaging over $\mathbf U$ gives unconditional strong FWER
control.
\end{proof}

\paragraph{Sensitivity to truncation and the number of blocks.}
We compared five-block gatekeeping with a two-family variant
that initially assigns $80\%$ of the overall level to the
primary family and $20\%$ to the secondary family. This 80/20
variant keeps the primary allocation the same as in the
five-block procedure. The main-text two-stage procedure starts
with all of the level in the primary family.

We used the same $10{,}000$ simulated datasets for both variants
within each scenario, with $m=1{,}000$, $20\%$ false nulls,
and $\alpha=0.05$. In the independent Gaussian design of
Section~\ref{sec:simulation-design}, half the false nulls had
testing shift $\delta_i=2.5$ and half had $\delta_i=4$.
Under strong screening, all false nulls had screening shift
$1.2|\delta_i|$, and the null selection probability was $0.02$.
Under incomplete screening, half the false nulls at each
effect size had screening shift $0.6|\delta_i|$ and the others
had zero screening shift. The null selection probability in
that scenario was $0.20$.

The screened hypotheses formed the primary family in both
variants. The two-family variant kept the nonselected hypotheses
in a single secondary family. The five-block variant split them
into four approximately equal-sized blocks in screening-rank
order and assigned each block $5\%$ of the initial level.
For each $\gamma\in\{0,0.5\}$, both variants used the same
truncation parameter in every nonterminal block and ordinary
Holm in the terminal block.

\begin{table}[!hb]
\centering
\caption{Power and empirical FWER (\%) for the 80/20
initial-allocation two-family variant and five-block gatekeeping.
Both variants initially assign $80\%$ of the level to the same
primary family. Power is the mean percentage of all false nulls
rejected. The final column gives five-block power minus
two-family power in percentage points, computed before rounding.}
\label{tab:app-gatekeeping-matched}
\small
\setlength{\tabcolsep}{4pt}
\begin{tabular}{lrrrrrr}
\hline
& & \multicolumn{2}{c}{Power (\%)} &
    \multicolumn{2}{c}{FWER (\%)} & Power change \\
Screening & $\gamma$ & Two families & Five blocks &
Two families & Five blocks & (pp) \\
\hline
Strong     & 0   & 35.59 & 35.83 & 2.73 & 2.69 &  0.24 \\
Strong     & 0.5 & 37.29 & 37.45 & 2.08 & 2.05 &  0.16 \\
Incomplete & 0   & 28.73 & 28.55 & 3.48 & 3.45 & -0.18 \\
Incomplete & 0.5 & 28.57 & 28.53 & 3.47 & 3.45 & -0.05 \\
\hline
\end{tabular}
\end{table}

With the primary allocation held fixed, the five-block and
two-family variants differed in power by at most $0.24$
percentage points across the settings examined
(Table~\ref{tab:app-gatekeeping-matched}). At a given $\gamma$,
the primary rejection sets were identical, so the differences
arose entirely among the nonselected hypotheses. Under strong
screening, increasing $\gamma$ from $0$ to $0.5$ raised power
by about $1.7$ percentage points with two families and $1.6$
points with five blocks. Under incomplete screening, additional
primary rejections were offset by losses in later testing.
Empirical FWER was below $5\%$ for both variants in every
setting examined.

\section{Additional Simulation Results}
\label{app:simulations}

\subsection{Two-Family Sensitivity Analyses}
\label{app:sim-two-family}

The recycling and truncation experiments each use $20{,}000$
replications per scenario. The two experiments use separate
Monte Carlo samples, and each uses a sample separate from
the main comparison. Within each scenario of an experiment,
all procedures or truncation settings are evaluated on the
same simulated datasets. The supplementary script
\texttt{Gatekeeping\_Simulation\_Audit.py} uses NumPy seeds
$8162026$ for recycling and $381816$ for truncation, with
one random number stream per experiment. The accompanying
\texttt{Gatekeeping\_Simulation\_Audit.csv} reports the
scenario-level estimates.

\paragraph{Effect of recycling.}
At $\gamma=0$, gatekeeping and screened Bonferroni make
identical primary rejections. Under stringent incomplete
screening, gatekeeping yields an average of $25.33$ true
secondary rejections, about $20$ of which are among false
nulls with zero screening shift. Secondary testing raises
power from $16.25\%$ for screened Bonferroni to $28.91\%$
for gatekeeping. Under uninformative screening, gatekeeping
yields an average of $24.04$ true secondary rejections and
attains $19.55\%$ power.

\paragraph{Effect of primary truncation.}
We vary $\gamma\in\{0,0.25,0.50,0.75\}$ and apply ordinary
Holm in the secondary family at the level transferred by
each rule. Under stringent incomplete screening, power at
$\gamma=0$ is $28.93\%$ in the truncation experiment
(Table~\ref{tab:sim-truncation}).

\begin{table}[t]
\centering
\caption{Empirical power (\%) of two-stage gatekeeping across
primary truncation settings. The screening cutoff is
$\lambda_0=0.20$ except under stringent incomplete screening
($\lambda_0=0.05$) and stringent strong screening
($\lambda_0=0.02$).}
\label{tab:sim-truncation}
\small
\begin{tabular}{@{}lrrrrr@{}}
\hline
Screening & False nulls (\%) & $\gamma=0$ & $\gamma=0.25$
          & $\gamma=0.50$ & $\gamma=0.75$ \\
\hline
Moderate              &  5 & 34.43 & 34.46 & 34.46 & 34.41 \\
Moderate              & 20 & 32.69 & 32.93 & 33.11 & 33.22 \\
Incomplete            & 20 & 27.87 & 27.47 & 26.88 & 25.88 \\
Incomplete, stringent & 20 & 28.93 & 28.37 & 27.53 & 26.01 \\
Strong, stringent     & 20 & 37.06 & 38.00 & 38.89 & 39.72 \\
\hline
\end{tabular}
\end{table}

Under stringent strong screening, increasing $\gamma$ from
$0$ to $0.75$ adds an average of $5.70$ true primary rejections
and reduces true secondary rejections by $0.37$. Under
stringent incomplete screening, the same change adds $1.67$
true primary rejections and reduces true secondary rejections
by $7.51$. In the latter setting, the mean level transferred
to the secondary family falls from $0.01542$ to $0.00405$.

Under the global null, empirical FWER is $5.045\%$ at all
four values of $\gamma$, with a Monte Carlo standard error of
approximately $0.155$ percentage points. On each dataset with
a nonempty primary family, the first primary cutoff is the
same for all four settings. A primary rejection is already
a false rejection under the global null, and no level is
transferred if there are no primary rejections. When the
primary family is empty, all four settings apply ordinary
Holm to the secondary family at the overall level. Thus the
indicator of a false rejection is identical across settings
on every global-null replication.

\subsection{Blockwise Sensitivity Analyses}
\label{app:sim-blockwise}

\paragraph{Sensitivity to the binary screening cutoff.}
In a separate experiment with $10{,}000$ paired replications
under strong screening and $20\%$ false nulls, we varied
$\lambda_0$ for the two-family weighted rule while keeping the
ten-block weighted rule fixed. Tightening the binary cutoff
from $\lambda_0=0.20$ to $\lambda_0=0.02$ raised two-family power
from $38.68\%$ to $52.94\%$. The ten-block rule attained $54.34\%$
power, so its advantage narrowed from $15.65$ to $1.40$
percentage points, computed before rounding.

\paragraph{Sensitivity to a reserve under incomplete screening.}
A separate five-block experiment examined incomplete
screening with $20\%$ false nulls. Power was $29.03\%$
with equal allocation and $25.87\%$ with the original
screening weights. In $93.0\%$ of replications, the
weighted rule assigned zero level to at least one block
that contained a false null. Reserving $10\%$ of the
level for equal allocation raised power to $29.44\%$.

\subsection{Gaussian Dependence Design and Nonnull Results}
\label{app:sim-dependence}

\paragraph{Design.}
We use $m=1{,}000$ hypotheses, $\alpha=0.05$, and $10{,}000$
replications per setting. The screening statistic remains
$U_i=\eta_i+\varepsilon_i$, with independent standard normal
screening errors. We generate the testing statistic as
\[
Z_i=\delta_i+\sqrt{\rho}\,A_{g(i)}
               +\sqrt{1-\rho}\,\xi_i,
\qquad P_i=2\Phi(-|Z_i|),
\]
where the $A_g$ and $\xi_i$ are mutually independent standard
normal variables, independent of the screening errors. We compare
three designs:
\begin{enumerate}
\item \emph{Independence:} $\rho=0$.
\item \emph{Block dependence:} $g(i)$ indexes one of 20 disjoint
covariance blocks of 50 hypotheses each. Distinct testing statistics
within the same covariance block have correlation $\rho$, and
testing statistics in different covariance blocks are independent.
\item \emph{Common-factor dependence:} $g(i)=1$ for every $i$,
so all pairs of distinct testing statistics have correlation $\rho$.
\end{enumerate}
For each dependent design, we use $\rho\in\{0.3,0.6\}$.

We examine the global null and two configurations with $20\%$
false nulls. In the nonnull configurations, half the false nulls
have $\delta_i=2.5$ and half have $\delta_i=4$. Under moderately
informative screening, $\eta_i=0.6|\delta_i|$ for every false null.
Under incomplete screening, half the false nulls at each effect
size have this screening shift and half have $\eta_i=0$.
The placement of signal types relative to the covariance blocks
is randomized in the simulation. For true nulls, we set
$\delta_i=\eta_i=0$.

The two-family procedures use $\lambda_0=0.20$. Gatekeeping
uses Bonferroni in the primary family and Holm in the secondary
family, corresponding to $\gamma=0$. The adaptive procedures
use $\lambda=0.5$. The blockwise procedures form five equal-sized
testing blocks by ranking the screening statistics. These testing
blocks are determined by the ranking and are distinct from the
covariance blocks of the data-generating model. Within each
setting, all procedures are applied to the same simulated datasets.

\begin{table}[t]
\centering
\caption{Empirical power (\%) under independence and Gaussian
dependence with $20\%$ false nulls and $\alpha=0.05$. Power is
the mean percentage of all false nulls rejected over $10{,}000$
replications per setting. The two five-block procedures use the
same rank partition.}
\label{tab:sim-dependence-power}
\small
\setlength{\tabcolsep}{4pt}
\begin{tabular}{lcrrrrrr}
\hline
& & Full & Gate- & Two-stage & Two-family
& \multicolumn{2}{c}{Five blocks}\\
Dependence & $\rho$ & Holm & keeping & adaptive & weighted
& Equal & Weighted \\
\hline
\multicolumn{8}{l}{\textit{Moderately informative screening}}\\
Independent   & 0   & 27.25 & 32.68 & 35.52 & 35.90 & 32.49 & 37.61 \\
Block         & 0.3 & 27.21 & 32.65 & 35.50 & 35.88 & 32.46 & 37.59 \\
Block         & 0.6 & 27.15 & 32.62 & 35.45 & 35.83 & 32.43 & 37.61 \\
Common factor & 0.3 & 27.22 & 32.65 & 35.41 & 35.82 & 32.43 & 37.54 \\
Common factor & 0.6 & 27.35 & 32.90 & 35.58 & 36.07 & 32.72 & 37.81 \\
\hline
\multicolumn{8}{l}{\textit{Incomplete screening}}\\
Independent   & 0   & 27.19 & 27.89 & 21.71 & 26.37 & 29.07 & 25.94 \\
Block         & 0.3 & 27.28 & 27.92 & 21.72 & 26.40 & 29.15 & 25.96 \\
Block         & 0.6 & 27.24 & 27.92 & 21.73 & 26.37 & 29.10 & 25.95 \\
Common factor & 0.3 & 27.20 & 28.06 & 21.68 & 26.36 & 29.07 & 25.90 \\
Common factor & 0.6 & 27.28 & 28.35 & 21.72 & 26.49 & 29.23 & 26.08 \\
\hline
\end{tabular}
\end{table}

\begin{table}[t]
\centering
\caption{Empirical FWER (\%) in the same nonnull settings
used in Table~\ref{tab:sim-dependence-power}, with $20\%$
false nulls and $10{,}000$ replications per setting.}
\label{tab:sim-dependence-fwer-nonnull}
\small
\setlength{\tabcolsep}{4pt}
\begin{tabular}{lcrrrrrr}
\hline
& & Full & Gate- & Two-stage & Two-family
& \multicolumn{2}{c}{Five blocks}\\
Dependence & $\rho$ & Holm & keeping & adaptive & weighted
& Equal & Weighted \\
\hline
\multicolumn{8}{l}{\textit{Moderately informative screening}}\\
Independent   & 0   & 3.83 & 2.97 & 4.32 & 4.24 & 4.48 & 4.39 \\
Block         & 0.3 & 3.90 & 3.00 & 4.58 & 4.58 & 4.67 & 4.66 \\
Block         & 0.6 & 2.92 & 2.43 & 4.27 & 4.17 & 3.64 & 4.01 \\
Common factor & 0.3 & 2.98 & 2.39 & 5.02 & 4.96 & 4.74 & 4.73 \\
Common factor & 0.6 & 1.34 & 1.38 & 4.90 & 4.70 & 4.54 & 4.66 \\
\hline
\multicolumn{8}{l}{\textit{Incomplete screening}}\\
Independent   & 0   & 4.11 & 3.51 & 4.68 & 4.67 & 4.69 & 4.63 \\
Block         & 0.3 & 4.28 & 3.48 & 4.88 & 4.78 & 4.90 & 5.07 \\
Block         & 0.6 & 2.67 & 2.93 & 4.08 & 4.01 & 3.41 & 3.93 \\
Common factor & 0.3 & 2.77 & 2.76 & 4.73 & 4.71 & 4.77 & 4.75 \\
Common factor & 0.6 & 1.38 & 1.79 & 5.30 & 5.06 & 4.82 & 5.16 \\
\hline
\end{tabular}
\end{table}

\paragraph{Power.}
The ranking of the procedures is unchanged across the dependence
settings within each screening scenario
(Table~\ref{tab:sim-dependence-power}). Under moderately informative
screening, the five-block weighted procedure has the highest power
in every setting, gaining about five percentage points over equal
allocation on the same rank partition. Under incomplete screening,
equal allocation has the highest power, exceeding the five-block
weighted procedure by about three percentage points. Gatekeeping
also exceeds full-family Holm in every incomplete-screening setting,
with gains of $0.64$ to $1.07$ percentage points. These comparisons
describe power at the same nominal level. The corresponding
nonnull FWER estimates are given in
Table~\ref{tab:sim-dependence-fwer-nonnull}.

\subsection{Same-Sample Design, Power, and Null Calibration}
\label{app:sim-same-sample}

\paragraph{Design.}
We generate two groups of four independent Gaussian observation
vectors, each containing $m=1{,}000$ features. Each vector has
unit marginal variances and common correlation $\rho$ across
distinct features. We use $\rho=0$ and $\rho=0.6$. The two
groups share the same covariance matrix. We consider the global
null and a configuration with $20\%$ false nulls. In the latter
configuration, the standardized mean contrast $\delta_i$ is
$2.5$ for half the false nulls and $4$ for the other half.
Specifically, the difference in population means is
$\delta_i\sqrt{1/4+1/4}$.

For feature $i$, let $D_i$ be the observed difference in sample
means divided by $\sqrt{1/4+1/4}$, and let $V_i$ be the
within-group residual sum of squares. We use the two-sided
pooled $t$-test with statistic
\[
T_i=\frac{D_i}{\sqrt{V_i/6}}
\]
and six degrees of freedom. The screening statistic is the
total sum of squares about the grand mean,
\[
U_i=D_i^2+V_i.
\]
Under a true null, $U_i$ has a $\chi^2_7$ distribution. In
the same-sample design, $U_i$ and $T_i$ use the same Gaussian
observations. In the independent-copy design, we compute $U_i$
from an independent dataset generated with the same group
sizes, means, and covariance matrix. We use the upper-tail
$\chi^2_7$ screening $p$-values in both designs.

We use $20{,}000$ paired replications per setting,
$\alpha=0.05$, a null selection probability of $0.20$ for
the two-family methods, and $\lambda=0.5$ for adaptive
Bonferroni. Gatekeeping uses Bonferroni in the primary family
and Holm in the secondary family. The blockwise methods use
five equal-sized rank blocks. The weighted methods use the
midpoint allocation rules defined above.

\paragraph{Power.}
Under feature independence, same-sample screening yields
modest increases in power. For example, five-block weighted
testing increases from $6.55\%$ to $7.40\%$.
At $\rho=0.6$, the same-sample design yields larger increases
in rejection rates among false nulls for the adaptive
procedures. These increases occur alongside elevated FWER.
For gatekeeping, power rises from $3.02\%$ to $3.61\%$
at $\rho=0.6$, with empirical FWER of $1.87\%$ and $1.81\%$,
respectively.

\begin{table}[t]
\centering
\caption{Power (\%) with $20\%$ false nulls. Each entry gives
independent-copy screening followed by same-sample screening.
Power is the mean percentage of all false nulls rejected.}
\label{tab:sim-same-sample-power}
\small
\setlength{\tabcolsep}{3pt}
\begin{tabular}{crrrrrr}
\hline
& Full & Gate- & Two-stage & Two-family
& \multicolumn{2}{c}{Five blocks}\\
$\rho$ & Holm & keeping & adaptive & weighted & Equal & Weighted\\
\hline
$0$   & 1.11 & 2.64 / 2.79 & 4.48 / 4.81
             & 4.22 / 4.51 & 2.51 / 2.73 & 6.55 / 7.40\\
$0.6$ & 1.10 & 3.02 / 3.61 & 9.96 / 13.99
             & 8.90 / 13.06 & 5.65 / 8.53 & 10.85 / 15.77\\
\hline
\end{tabular}
\end{table}

\paragraph{Null calibration after screening.}
Among screened-in true nulls, the pooled fraction with
$P_i\leq 0.001$ ranged from $0.097\%$ to $0.102\%$ under
independent-copy screening and from $0.092\%$ to $0.101\%$
under same-sample screening. These fractions are close to
the reference value of $0.1\%$. They assess calibration
conditional on a feature passing its own screen. The FWER
theorems involve conditioning on the full screening vector,
and the adaptive procedures also use the joint distribution
of the testing $p$-values. The empirical FWER results show
why both aspects matter even when this marginal diagnostic
looks well calibrated.

\bibliographystyle{plainnat}
\bibliography{ref_mcp}   

\end{document}